\documentclass[aps,prl,twocolumn,superscriptaddress,amsmath,amssymb,floatfix]{revtex4-2}
\usepackage[utf8]{inputenc}
\DeclareUnicodeCharacter{03BD}{\ensuremath{\nu}}
\usepackage{graphicx}
\usepackage{bm}
\usepackage{xcolor}
\usepackage{booktabs}
\usepackage[colorlinks,citecolor=blue,linkcolor=blue,urlcolor=blue]{hyperref}

\newcommand{\Tr}{\mathrm{Tr}}
\newcommand{\ket}[1]{|#1\rangle}
\newcommand{\bra}[1]{\langle#1|}
\renewcommand{\vec}[1]{\bm{#1}}

\makeatletter\@booleantrue\acknowledgments@sw\makeatother%
\begin{document}

\title{When quasiparticles are not enough: Emergent integrability and exact entanglement dynamics in noisy fermions}

\author{Vincenzo Alba}
\affiliation{Dipartimento di Fisica dell'Universit\`a di Pisa and INFN, Sezione di Pisa, I-56127 Pisa, Italy}

\begin{abstract}
We derive exact results for the entanglement dynamics of the $\nu$-QSSEP, a model of free fermions
hopping with noisy amplitudes that are periodic in space with period $\nu$. The noise-averaged
moments of the correlation matrix evolve with a generator that is a sum of squares of collective
$su(\nu)$ generators; for $\nu=2$ it is a direct sum of all-to-all spin-$1$ XXZ models with
momentum-dependent couplings. In the diffusive scaling limit the slow dynamics is governed by the
rational spin-$1$ Gaudin model, which is integrable and solvable by Bethe ansatz; for general $\nu$
we conjecture, and verify for $\nu=3,4$, that it is governed by rational $su(\nu)$ Gaudin models. The entanglement entropy decomposes into clusters of
correlators: pairs behave as diffusing quasiparticles, clusters of pairs enter with weights fixed by
the fermionic trace, which can be negative, and connected clusters decay faster. This yields the
exact expansion of the entropy at large $t/\ell^2$, which we verify against numerical simulations.
\end{abstract}

\maketitle

\paragraph*{Introduction.}
Exactly solvable many-body dynamics is valuable in its own right, both as a benchmark and as a
window on mechanisms that approximate approaches can miss. Beyond free and Bethe-ansatz integrable
models, notable examples are the Rule 54 cellular automaton~\cite{bobenko1993two,prosen2016integrability,prosen2017exact,klobas2019time,buca2021rule,klobas2021exact,klobas2021entanglement}, dual-unitary
circuits~\cite{bertini2019exact,bertini2019entanglement,gopalakrishnan2019unitary,piroli2020exact,claeys2020maximum,claeys2021ergodic,claeys2022emergent,claeys2022exact}, and integrable
Lindbladians~\cite{medvedyeva2016exact,essler2020integrability,ziolkowska2020yang,buca2020dissipative,deleeuw2021contructing,deleeuw2022bethe}.
A key question is how entanglement spreads, in particular in diffusive
systems~\cite{kim2013ballistic,nahum2017quantum,znidaric2020entanglement,pozsgay2026square}. In ballistic integrable
systems it is described by the quasiparticle
picture~\cite{calabrese2005evolution,fagotti2008evolution,alba2017entanglement,alba2018entanglementdynamics,alba2021generalized},
whereas in chaotic and monitored systems one relies on random circuits and coarse-grained
descriptions~\cite{nahum2017quantum,jonay2018coarse,skinner2019measurement}.

Noisy free fermions sit in between. The dynamics preserves Gaussianity, but the noise makes
transport diffusive, and the infinitesimal Hamiltonians $dH_t$ do not commute at different times:
the noise-averaged dynamics is a genuinely interacting problem that nevertheless remains
controllable. The paradigm is the quantum symmetric simple exclusion process (QSSEP), in which
every bond carries an independent Brownian hopping amplitude, a quantum extension of macroscopic
fluctuation theory (MFT)~\cite{bernard2019open,bauer2019equilibrium,bernard2021can,bernard2021solution,hruza2023coherent,barraquand2025introduction}.
Its stationary entanglement~\cite{bernard2021entanglement,bernard2023exact}, the dynamics of its
fluctuations~\cite{bernard2022dynamics}, and its large deviations~\cite{bernard2025large} have been
characterized, and an interacting version, which interpolates between coherent and incoherent
diffusion, has been solved~\cite{bernard2026interacting}; more generally, transport in noisy free fermions displays
universal features~\cite{costa2026emergence}. After
quenches from product states, the entanglement growth of the QSSEP is controlled by the classical
SSEP~\cite{mcculloch2026typicality}, as is the $O(\sqrt t)$ growth of the operator entanglement in
Brownian free fermions~\cite{tonetto2026free}. Exact results beyond such classical mappings are,
however, scarce.

\begin{figure*}[t]
\centering
\includegraphics[width=\textwidth]{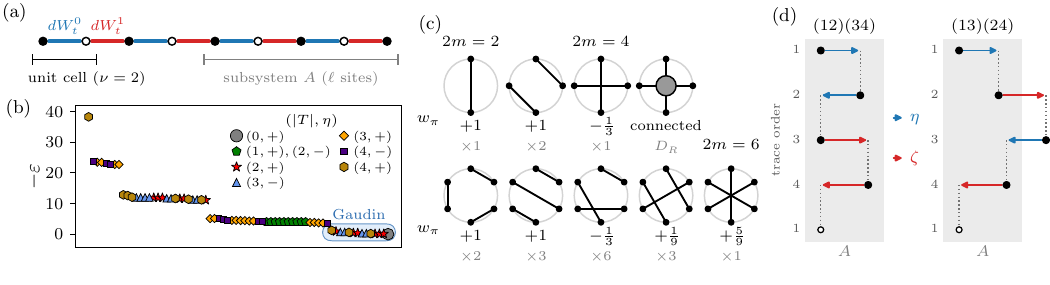}
\caption{(a) The $\nu$-QSSEP for $\nu=2$: the two types of bonds are driven by independent Wiener
processes $dW^0_t$, $dW^1_t$. (b) Spectrum of $\mathcal{L}_4$ ($k_j=2\pi j/L$, $L=16$),
eigenvalues sorted by $-\varepsilon$; symbols give the block $(|T|,\eta)$ of Eq.~\eqref{eq:HT}. The
shaded box marks the $C_4=14$ slow modes, governed by the Gaudin model in the diffusive limit.
(c) Pairings of $2m=2$, $4$ (top) and $6$ (bottom) correlators, one per class, with weights $w_\pi$
[Eq.~\eqref{eq:cluster}] and multiplicities (gray); the blob is the connected cluster $D_R$.
(d) Positions of the $2m=4$ correlators along the trace for the pairings $(12)(34)$ and $(13)(24)$,
with the same jumps $\eta$, $\zeta$: only the first fits inside $A$ (a single pair, as in $D_2$, makes one
excursion of span $|\eta|$).}
\label{fig:schematic}
\end{figure*}

\begin{figure}[t]
\centering
\includegraphics[width=\linewidth]{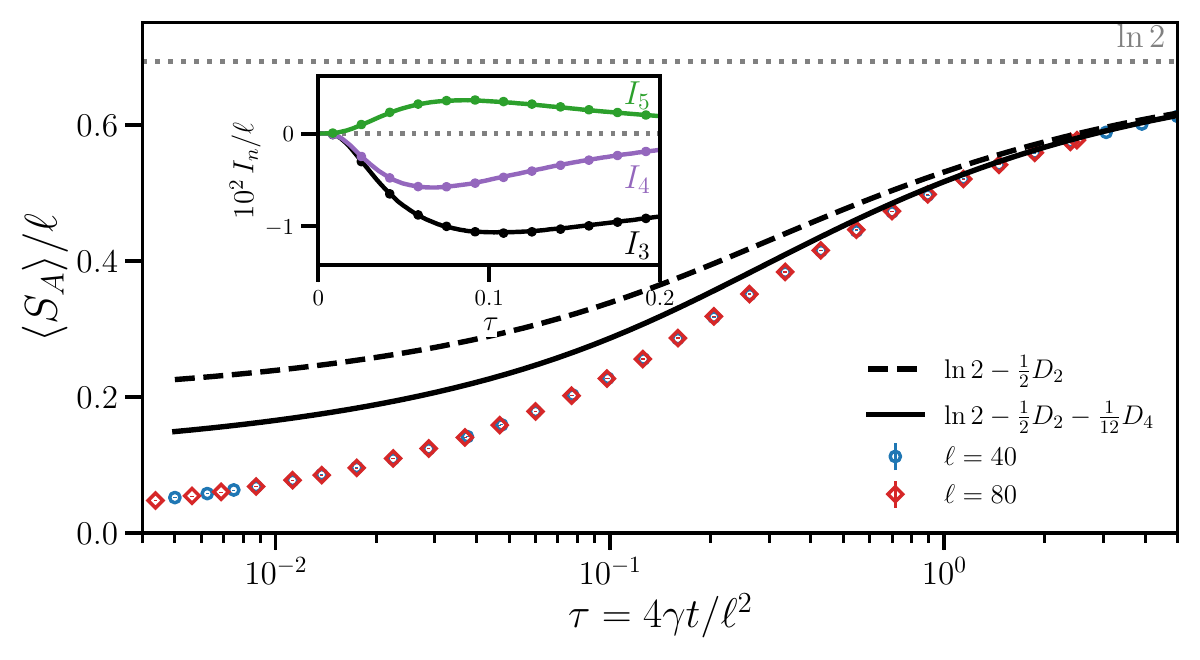}
\caption{Entanglement entropy after the quench from the N\'eel state for $\ell=40,80$ (symbols).
Lines: Eq.~\eqref{eq:S-late} with the full functions $D_{2m}(\tau)$, truncated after $D_2$ (dashed) and $D_4$
(full). Inset: $n$-partite information of adjacent intervals of length $\ell/4$
($I_3$, $I_4$) and $\ell/5$ ($I_5$); lines: $\ell=80$, symbols: $\ell=40$.}
\label{fig:entropy}
\end{figure}

Here we consider the
$\nu$-QSSEP~\cite{alba2026extension,russotto2025dynamics,russotto2026inhomogeneous}, in which the noise
is periodic with period $\nu$. Averaged over the noise, the $n$-th moments of the correlation matrix
obey linear equations of motion. Their generator $\mathcal L_n$ is time independent and acts as an
imaginary-time Hamiltonian for $n$ interacting ``particles'', the correlators; its spectrum
controls how the entanglement relaxes. We derive three results. (i) $\mathcal L_n$ is a quantum spin chain built from collective
$su(\nu)$ generators; for $\nu=2$ it is a direct sum of all-to-all spin-$1$ XXZ models, which are not
integrable. (ii) In the diffusive scaling limit the slow modes are governed by a rational Gaudin
model~\cite{gaudin1976diagonalisation,sklyanin1989separation,dukelsky2004colloquium} with spin-$1$
sites, and are therefore integrable [Fig.~\ref{fig:schematic}(b)]. We conjecture, and verify for
$\nu=3,4$, that the same holds for general $\nu$ with $su(\nu)$ Gaudin models, which strongly suggests
that also the QSSEP limit $\nu=L\to\infty$ is integrable. (iii) After the quench from the N\'eel
state, the entanglement entropy of an interval of $\ell$ sites has the exact large-time expansion
\begin{equation}
	\label{eq:S-late}
	\ln2-\frac{\langle S_A\rangle}{\ell}=\frac{D_2}{2}+\frac{D_4}{12}+\frac{D_6}{30}+\cdots,
\end{equation}
where the $D_{2m}$ depend only on $\tau=4\gamma t/\ell^2$. The first term is the quasiparticle picture:
pairs of correlated fermions that move as independent random walkers, as for homogeneous
noise~\cite{alba2026extension}. The other terms go beyond it: groups of walkers interfere, with
weights fixed by the fermionic trace that can be negative, and connected clusters of correlators
contribute as well [Fig.~\ref{fig:entropy}]. These clusters have no counterpart in the classical
description of the QSSEP~\cite{mcculloch2026typicality,tonetto2026free}, and they generate genuinely
multipartite correlations.

\paragraph*{Model.}
We consider spinless fermions on a ring of $L$ sites with the stochastic Hamiltonian
\begin{equation}
	\label{eq:model}
	dH_t=\sqrt{\gamma}\sum_{j=1}^{L}\Big(c^\dagger_{j+1}c_j\,dW^{[j]}_t+\mathrm{h.c.}\Big),\qquad [j]\equiv j\bmod\nu,
\end{equation}
where $dW^\rho_t$, $\rho=0,\dots,\nu-1$, are independent complex Wiener increments,
$dW^\rho_td\bar W^\sigma_t=\delta_{\rho\sigma}dt$ [Fig.~\ref{fig:schematic}(a)]. For $\nu=L$ every bond
has its own noise, and Eq.~\eqref{eq:model} is the QSSEP~\cite{bernard2019open}.  Gaussian states remain Gaussian,
and the entanglement of a subsystem $A$ of $\ell$ sites follows from the restricted correlation
matrix $G_A$, with $G_{ij}=\Tr(\rho_t c_j^\dagger c_i)$, as
$S_A=-\Tr[G_A\ln G_A+(1-G_A)\ln(1-G_A)]$~\cite{peschel2009reduced}.

Since the noise is periodic, we introduce the $N=L/\nu$ momenta $k=2\pi j/N$ and
$c_{\nu n+\rho}=N^{-1/2}\sum_ke^{ikn}c_{k,\rho}$, where $n$ labels the unit cells and
$\rho=0,\dots,\nu-1$ the $\nu$ sites of a unit cell (unit-cell sites). Then $dH_t=\sqrt\gamma\sum_kc_k^\dagger h_kc_k$, with
$c_k=(c_{k,0},\dots,c_{k,\nu-1})^T$ and the $\nu\times\nu$ matrix
$h_k=\sum_\rho\big(\omega_\rho(k)\,dW^\rho_t\,E_{\rho+1,\rho}+\mathrm{h.c.}\big)$. Here
$(E_{\rho\sigma})_{ab}=\delta_{a\rho}\delta_{b\sigma}$ are the matrix units that describe the hoppings
within a cell, indices are taken modulo $\nu$, and the phase $\omega_\rho$ equals $1$, except for
the bond that crosses the unit cell, $\omega_{\nu-1}(k)=e^{-ik}$. For $\nu=2$,
$h_k=\mathrm{Re}(a_k)\,\sigma^x+\mathrm{Im}(a_k)\,\sigma^y$ with $a_k=dW^0_t+d\bar W^1_te^{ik}$. Each momentum
sector evolves with $U_k=e^{-i\sqrt\gamma h_k}$, but the same noise acts on all the momenta, so the
sectors are correlated. For translation-invariant initial states the correlation matrix stays
block diagonal in momentum, and its $\nu\times\nu$ blocks
$G^{\rho\sigma}_{kk}=\langle c^\dagger_{k,\sigma}c_{k,\rho}\rangle$ evolve as $G_{kk}\to U_kG_{kk}U_k^\dagger$.
Writing $h_k=\sum_{\rho,a}dX^\rho_a\,H_{\rho a}(k)$ in terms of the real increments
$dW^\rho_t=(dX^\rho_x+i\,dX^\rho_y)/\sqrt2$, with $dX^\rho_adX^\sigma_b=\delta_{\rho\sigma}\delta_{ab}dt$,
the It\^o rule gives
\begin{equation}
	\label{eq:sde}
	dG_{kk}=-i\sqrt\gamma\,[h_k,G_{kk}]-\frac{\gamma}{2}\sum_{\rho,a}\big[H_{\rho a},[H_{\rho a},G_{kk}]\big]\,dt,
\end{equation}
with $H_{\rho x}=(\omega_\rho E_{\rho+1,\rho}+\mathrm{h.c.})/\sqrt2$ and
$H_{\rho y}=(i\,\omega_\rho E_{\rho+1,\rho}+\mathrm{h.c.})/\sqrt2$, which depend on $k$ through $\omega_\rho$. We regard each block as a vector $\ket{G_{kk}}$ of
dimension $\nu^2$. The It\^o rule then gives 
\begin{equation}
	\label{eq:Ln}
	\frac{d}{dt}\Big\langle\bigotimes_{j=1}^nG_{k_jk_j}\Big\rangle=\gamma\mathcal{L}_n\Big\langle\bigotimes_{j=1}^nG_{k_jk_j}\Big\rangle,
\end{equation}
with
\begin{equation}
	\mathcal{L}_n=-\frac12\sum_{\rho,a}\Big(\sum_{j=1}^n\mathcal{H}^{(j)}_{\rho a}\Big)^2,
\end{equation}
where $\mathcal{H}^{(j)}_{\rho a}=H_{\rho a}(k_j)\otimes\openone-\openone\otimes H_{\rho a}(k_j)^T$ acts
on the $j$-th block. The dynamics of the moments $\langle\Tr(G_A^n)\rangle$, and
hence the entanglement entropy, follow from $e^{\gamma t\mathcal{L}_n}$.

\paragraph*{Spin-chain mapping.}
We first consider $\nu=2$. The row and column indices of a block are then two spins $1/2$, and
$s^a_j=(\sigma^a\otimes\openone-\openone\otimes\sigma^{aT})/2$ is their total spin, acting on correlator $j$.
Since $\frac12\otimes\frac12=0\oplus1$, the identity is a singlet and the traceless part of
$G_{k_jk_j}$ is a spin $1$. In terms of the matrix units $E_{\rho\sigma}$ acting on the $j$-th correlator, 
the singlet $\ket{s_j}$ and the
triplet states $\ket{m_j}$, $m=0,\pm1$, of correlator $j$ are
\begin{equation}
	\label{eq:dictionary}
	\begin{aligned}
		&\ket{s_j}=\frac{\ket{E_{00}}+\ket{E_{11}}}{\sqrt2},&&\ket{0_j}=\frac{\ket{E_{00}}-\ket{E_{11}}}{\sqrt2},\\
		&\ket{{+1}_j}=-e^{-ik_j/2}\ket{E_{01}},\quad&&\ket{{-1}_j}=e^{ik_j/2}\ket{E_{10}},
	\end{aligned}
\end{equation}
where the phases $e^{\mp ik_j/2}$ correspond to the symmetric frame introduced below. The singlet
$\ket{s_j}$ is invariant under $\mathcal{L}_n$, which expresses the conservation of the trace of
each correlator; in particular, $\otimes_{j=1}^n\ket{s_j}$ is annihilated by $\mathcal{L}_n$ and
corresponds to the steady state. Since $\mathcal{L}_n$ commutes with every $\vec s_j^{\,2}$, the
number of correlators in the triplet is also conserved. Finally, we restrict to the sector with
zero total magnetization, which is the one that
determines the diffusive dynamics at long times. With the total spin $\vec{S}=\sum_j\vec{s}_j$ and
its twisted version $\tilde{\vec S}=e^{-iK}\vec{S}e^{iK}$, $K=\sum_jk_js^z_j$, in this sector
Eq.~\eqref{eq:Ln} becomes
\begin{equation}
	\label{eq:two-casimirs}
	\mathcal{L}_n=-\vec{S}^2-\tilde{\vec S}^{\,2}.
\end{equation}
We work in the symmetric frame, in which every bond carries the same phase $e^{-ik/\nu}$; it is
obtained by the rotation $G_{kk}\to V_kG_{kk}V_k^\dagger$, with $V_k=e^{-ikD}$ and
$D=\mathrm{diag}(0,1,\dots,\nu-1)/\nu$ (End Matter). In this frame and in the basis~\eqref{eq:dictionary},
each sector with a fixed set $T$ of correlators in the triplet is an all-to-all spin-$1$ XXZ model,
\begin{equation}
	\label{eq:HT}
	H_T=-4|T|-4\sum_{i<j\in T}\Big[s^z_is^z_j+\cos\frac{k_i-k_j}{2}\,\big(s^x_is^x_j+s^y_is^y_j\big)\Big].
\end{equation}
Eq.~\eqref{eq:HT} is also invariant under a global spin
flip, a further $\mathbb{Z}_2$ symmetry, so the spectrum splits into blocks labelled by
$(|T|,\eta)$, with $\eta=\pm1$ the parity [Fig.~\ref{fig:schematic}(b)]. 
At equal momenta $\mathcal{L}_n=-2\vec{S}^2$, and the spectrum is that of $2n$ spins $1/2$~\cite{SM}. For generic momenta, instead, Eq.~\eqref{eq:HT} is, to the best of our
knowledge, not integrable.

For generic $\nu$ the structure is the same: $\mathcal L_n$ is a sum over the $\nu$ bonds of the squared
collective pseudospins of the two unit-cell sites that they connect, and only the bond that crosses
the unit cell is twisted by the momenta~\cite{SM}.

\paragraph*{Diffusive limit and Gaudin integrability.}
In the diffusive limit $\ell,\gamma t\to\infty$ at fixed $\gamma t/\ell^2$, the relevant momentum
differences are $k_{ij}=k_i-k_j\sim1/\ell$, and the dynamics is restricted to the total-spin singlets of each block, i.e., to
the slow modes [shaded box in Fig.~\ref{fig:schematic}(b)]. To
derive their effective generator, we split Eq.~\eqref{eq:HT} as $H_T=H_0+V$, with $H_0=-2\vec S^2$ the
equal-momentum part and $V\simeq\frac12\sum_{i<j\in T}k_{ij}^2(s^x_is^x_j+s^y_is^y_j)$.
The slow modes are the zero modes of $H_0$, with projector $P$ on the
total-spin singlets, separated by a gap $4\gamma$ from the $j=1$ sector. To leading order the
effective generator is $\gamma PVP$. Since $P$ is rotationally invariant, the Wigner--Eckart theorem
gives $Ps^a_is^b_jP=\frac{\delta_{ab}}{3}P\,\vec s_i\cdot\vec s_j\,P$, and~\cite{SM}
\begin{equation}
	\label{eq:Heff}
	H_{\rm eff}=\frac{\gamma}{3}\sum_{i<j\in T}k_{ij}^2\,\vec s_i\cdot\vec s_j=-\frac{\gamma}{3}\Big(\sum_{i\in T}k_i\vec s_i\Big)^2\Big|_{\rm singlets},
\end{equation}
where the second form follows from $\sum_i\vec s_i=0$ on the singlets.

The same dynamics is obtained by considering spins $1$ coupled with different strengths $k_i$ to a
common, isotropic, white-noise magnetic field $\vec B(t)$, $H(t)=\sum_ik_i\,\vec s_i\cdot\vec B(t)$ with
$\langle B_a(t)B_b(t')\rangle=\frac{2\gamma}{3}\delta_{ab}\delta(t-t')$: averaging over the noise gives
Eq.~\eqref{eq:Heff}.  As in central-spin and Richardson--Gaudin
problems~\cite{dukelsky2004colloquium}, the inhomogeneity generates a Gaudin structure:
Eq.~\eqref{eq:Heff} is a linear combination of the commuting rational Gaudin Hamiltonians, with
inhomogeneities given by the momenta~\cite{gaudin1976diagonalisation,sklyanin1989separation},
\begin{equation}
	\label{eq:gaudin}
	H_{\rm eff}=-\frac{2\gamma}{3}\Big[3\sum_{i\in T}k_i^2+\sum_{i\in T}k_i^3R_i\Big],\quad
	R_i=\sum_{j\ne i}\frac{\vec s_i\cdot\vec s_j}{k_i-k_j},
\end{equation}
with $[R_i,R_j]=0$. The diffusive limit of the $\nu$-QSSEP is therefore integrable. It belongs to the
same class of Gaudin magnets as the integrable multistate Landau--Zener
problems~\cite{sinitsyn2018integrable,yuzbashyan2018integrable}. The spectrum is obtained by the Bethe ansatz: the singlets
of $|T|$ spins are described by $|T|$ roots $w_a$ that satisfy 
\begin{equation}
	\label{eq:bae}
	\sum_{i\in T}\frac{1}{w_a-k_i}=\sum_{b\ne a}\frac{1}{w_a-w_b},
\end{equation}
and the eigenvalues of $R_i$ are $r_i=\sum_{j\ne i}(k_i-k_j)^{-1}+\sum_a(w_a-k_i)^{-1}$ (see~\cite{SM} for their numerical solution). 
The number of slow modes is $C_n=\sum_m\binom{n}{m}R_m$, with $R_m=1,0,1,1,3,6,15,\dots$
the number of singlets of $m$ spins $1$ (Motzkin sums). 

We conjecture that this structure persists for generic $\nu$. Precisely, the effective generator of
the slow modes reads
\begin{equation}
	\label{eq:Heff-nu}
	H_{\rm eff}=-\frac{2\gamma}{\nu(\nu^2-1)}\Big(\sum_ik_iT_i\Big)^2\Big|_{\rm singlets},
\end{equation}
where the $\nu^2-1$ operators $T^a_i$ generate the unitary rotations among the $\nu$ unit-cell sites on correlator
$i$. We derived Eq.~\eqref{eq:Heff-nu} explicitly for $\nu=3$ (End Matter), and checked it against
the exact spectrum of $\mathcal{L}_n$ for $\nu=3,4$ and $n\le4$. The slow modes then form an $su(\nu)$
Gaudin magnet, which is integrable and solved by a nested Bethe ansatz with $\nu-1$ species of
roots~\cite{feigin1994gaudin}.

\paragraph*{Entangled cluster expansion.}
We now apply these results to the N\'eel state ($\nu=2$), in which every correlator starts as
$G_{kk}=E_{00}$. In the basis~\eqref{eq:dictionary},
\begin{equation}
	\label{eq:neel}
	\ket{E_{00}}=\frac{\ket{s}+\ket{0}}{\sqrt2},\qquad
	\ket{E_{00}}^{\otimes n}=2^{-n/2}\sum_{T}\ket{0}^{\otimes T}\otimes\ket{s}^{\otimes T^c},
\end{equation}
where $T$ runs over the subsets of the $n$ correlators and $T^c$ is its complement, i.e., the
initial state is a superposition of all the blocks $T$. The cyclic trace that enters
$\Tr(G_A^n)$ is the overlap
$\langle\Tr(G_{k_1k_1}\cdots G_{k_nk_n})\rangle_t=\bra{R}e^{\gamma t\mathcal{L}_n}\ket{E_{00}}^{\otimes n}$, with
$\ket{R}=\sum_{\rho_1,\dots,\rho_n}\ket{E_{\rho_1\rho_2}}\otimes\ket{E_{\rho_2\rho_3}}\otimes\cdots\otimes\ket{E_{\rho_n\rho_1}}$.
A correlator in the singlet, $\ket{s}=\openone/\sqrt2$, is not affected by the noise and drops out
of the trace. The block
$T$ therefore only sees the cyclic trace $\ket{R^{(m)}}$ of its $m=|T|$ correlators, taken in the
induced order:
\begin{equation}
	\label{eq:trace-blocks}
	\big\langle\Tr(G_{k_1k_1}\cdots G_{k_nk_n})\big\rangle_t=\sum_T2^{-n+m/2}\bra{R^{(m)}}e^{\gamma tH_T}\ket{0}^{\otimes m}.
\end{equation}
The trace is invariant under a common rotation of all the correlators, so $P\ket{R^{(m)}}=\ket{R^{(m)}}$. 
In the diffusive limit only the singlet component
$P\ket{0}^{\otimes m}$ of the initial state matters. It vanishes for odd $m$, because the singlets of
$m$ spins $1$ have spin-flip parity $(-1)^m$, whereas $\ket{0}^{\otimes m}$ is even. Each even block
thus contributes through
$F_m=\bra{R^{(m)}}e^{tH_{\rm eff}}P\ket{0}^{\otimes m}/\bra{R^{(m)}}0^{\otimes m}\rangle$, with $F_m(k;0)=1$.

To obtain $\Tr(G_A^n)$ we return to real space. Following Ref.~\cite{alba2026extension}, we obtain 
\begin{multline}
	\label{eq:Mn-xi}
	\langle\Tr(G_A^n)\rangle\simeq2^{1-n}\sum_{T\,{\rm even}}\Big(\frac{\ell}{4}\Big)^n
	\prod_{j=1}^n\left(\int\frac{dk_j}{2\pi}\int_{-1}^1d\xi_j\right)\\
	\times e^{\frac{i\ell}{4}\sum_jk_j(\xi_j-\xi_{j+1})}\prod_{j=1}^nw(k_j-k_{j-1})\,F_{|T|}(k_T;t),
\end{multline}
where $w(k)=(k/2)/\sin(k/2)$, $k_0\equiv k_n$, and positions $\xi\in[-1,1]$ in units of $\ell/4$ cells. 
In the scaling limit $w\simeq1$. Each block of Eq.~\eqref{eq:Mn-xi} is evaluated in four steps.
(i) The momenta that are not in $T$ give $\frac{4}{\ell}\delta(\xi_j-\xi_{j+1})$, identifying the
positions of the neighbours of each correlator in the singlet. Only the $m=|T|$ positions of the
block survive, with the phase $\frac{i\ell}{4}\sum_{j\in T}k_j(\xi_j-\xi_{j'})$, where $j'$ is the next
element of $T$ along the trace, and the prefactor $(\ell/4)^m$. (ii) $F_m$ and the phase depend only
on the momentum differences [cf.~Eq.~\eqref{eq:Heff}]. The integrand does not depend on $k_m$, which
can be set to $0$, integrating over the remaining $m-1$ momenta. (iii) We rescale $x_j=(\xi_j+1)/2\in[0,1]$ and $k_j\to2k_j/\ell$, i.e., we measure momenta in
units of $2/\ell$. The phase becomes $i\sum_{j}k_j(x_j-x_{j'})$, while $\gamma t\,k_{ij}^2\to\tau k_{ij}^2$,
with $\tau=4\gamma t/\ell^2$, so that the block depends on $t$ and $\ell$ only through $\tau$, and the
prefactor becomes $(\ell/4)^m\,2^m\,(2/\ell)^{m-1}=\ell/2$. (iv) Since
$\sum_jk_j(x_j-x_{j'})=\sum_jx_j(k_j-k_{j-1})$, with $k_{j-1}$ the momentum of the previous element of
$T$, the integrals over the positions factorize,
$\prod_j\int_0^1dx_j\,e^{ix_j(k_j-k_{j-1})}=\prod_jg(k_j-k_{j-1})$, with $g(q)=(e^{iq}-1)/(iq)$. Each
block of $m$ correlators thus contributes $\frac{\ell}{2}2^{1-n}D_m(\tau)$, with $\tau=4\gamma t/\ell^2$, and
in the scaling limit $\ell\to\infty$ at fixed $\tau$ we find
\begin{equation}
	\label{eq:Mn}
	\big\langle\Tr(G_A^n)\big\rangle\simeq\frac{\ell}{2^n}\sum_{m\ge0}\binom{n}{2m}D_{2m}(\tau),
\end{equation}
with
\begin{equation}
	\label{eq:Dm}
	D_{2m}(\tau)=\int\frac{d^{2m-1}k}{(2\pi)^{2m-1}}\,F_{2m}(k;\tau)\prod_{j=1}^{2m}g(k_j-k_{j-1}),
\end{equation}
where $k_0=k_{2m}=0$, and $\gamma t\to\tau$ in $F_{2m}$. Here $D_0=1$, and $D_{2m}(0)=1$. 
By Taylor expanding a generic function $\mathcal{F}$ one obtains 
$\langle\Tr\mathcal{F}(G_A)\rangle\simeq\ell\sum_m\mathcal{F}^{(2m)}(\frac12)D_{2m}/[(2m)!4^m]$, and in particular
\begin{equation}
	\label{eq:S}
	\langle S_A\rangle\simeq\ell\Big[\ln2-\sum_{m\ge1}\frac{D_{2m}(\tau)}{2m(2m-1)}\Big].
\end{equation}

\begin{figure}[t]
\centering
\includegraphics[width=\linewidth]{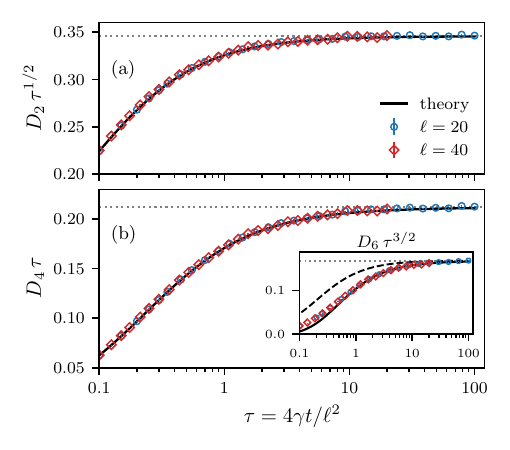}
\caption{Scaling functions times their large-$\tau$ power: (a) $D_2\tau^{1/2}$, (b) $D_4\tau$ and (inset)
$D_6\tau^{3/2}$, versus $\tau=4\gamma t/\ell^2$. Symbols: numerics for $\ell=20$ and $40$ ($L=1600$),
extracted from $\langle\Tr(G_A^n)\rangle$ via Eq.~\eqref{eq:Mn}. Full lines: $D_2$ of Eq.~\eqref{eq:D2},
the exact $D_4$, and the multi-walker plus walker$\times$cluster terms of $D_6$. Dashed line:
three-walker part of $D_6$. Dotted lines: asymptotic values $c_{2m}$ [Eq.~\eqref{eq:cm}].}
\label{fig:Dn}
\end{figure}

The functions $D_{2m}$ have a transparent physical structure. For a single pair,
$F_2=e^{-\frac23\tau k^2}$, the pair singlet can be viewed as a quasiparticle that performs a random walk,
and $D_2=\int dx\,P(x)\max(1-|x|,0)$ is the probability that it stays within $A$, with $P$ a
Gaussian of variance $\tilde\sigma^2=\frac43\tau$ (positions in units of the interval length, i.e.,
of $\ell/2$ unit cells). We test all the predictions against simulations of the quantum trajectories
of Eq.~\eqref{eq:model} from the N\'eel state ($\gamma=\frac12$, $\ell\le80$, up to $2\times10^4$
realizations; End Matter). $D_2$ agrees with the data within at all $\tau$ (see Fig.~\ref{fig:Dn}(a)).
If all the $D_{2m}$ were equal to
$D_2$, Eq.~\eqref{eq:S} would give
\begin{equation}
	\label{eq:D2}
	\langle S_A\rangle=\ln2\int d\xi\,\min(2|\xi|,\ell)\,P(\xi,t),
\end{equation}
with $P(\xi,t)$ a Gaussian of variance $\frac43\gamma t$ ($\xi$ in units of unit cells). This is the
same formula as for the homogeneous case $\nu=1$~\cite{alba2026extension}, where $P(\xi,t)$ has variance
$2\gamma t$. At the level of single pairs, the period of the noise only redefines the variance

The actual $D_{2m}$ differ from $D_2$. Nevertheless, pairs control the behaviour at large $\tau$. 
A pairing $\pi$ groups the $2m$ correlators of
the block into $m$ pairs $(ij)$; there are $(2m-1)!!$ of them, e.g., $(12)(34)$, $(14)(23)$ and
$(13)(24)$ for $2m=4$. Pairings corresponds to identified momenta $k_i=k_j$. Placing the correlators on a circle in the cyclic order of the trace and
joining the paired ones by chords, each $\pi$ becomes a chord diagram, which is non-crossing if no
two chords intersect [Fig.~\ref{fig:schematic}(c)]. To each $\pi$ we associate the state $\ket\pi$ in
which the two spins $1$ of every pair are coupled into a total-spin singlet. If the momenta coincide
within each pair, $\sum_ik_i\vec s_i=\sum_{(ij)\in\pi}k_i(\vec s_i+\vec s_j)$ annihilates $\ket\pi$,
which is then a zero mode of Eq.~\eqref{eq:Heff}. Close to this manifold the pairs decouple, since
$\bra\pi\vec s_a\cdot\vec s_b\ket\pi$ vanishes unless $a,b$ form a pair, and each singlet decays as an
isolated pair, $F_{2m}\simeq w_\pi\prod_{(ij)\in\pi}e^{-\frac23\tau k_{ij}^2}$, with
$w_\pi=\bra{R^{(2m)}}\pi\rangle\langle\pi\ket{v}/\bra{R^{(2m)}}v\rangle$ and $\ket v=P\ket0^{\otimes2m}$. At large
$\tau$ the Gaussians confine the momenta to these manifolds, and
\begin{equation}
	\label{eq:cluster}
	D_{2m}=\sum_\pi w_\pi D_\pi+\big(\text{connected clusters}\big).
\end{equation}
In real space each cluster is a closed walk of $2m$ jumps along the trace (forming a closed polymer
with bonds of random length): $m$ jumps
$\eta_1,\dots,\eta_m$, independent and Gaussian with variance $\tilde\sigma^2$ as for $D_2$, and $m$ opposite
jumps $-\eta_1,\dots,-\eta_m$, each jump being paired with its opposite. All the pairings occur, with
weights $w_\pi$ that depend on whether the pairs are nested or crossed [Fig.~\ref{fig:schematic}(c)]:
with the same jumps, a nested pairing makes separate excursions, whereas a crossed one stacks them
[Fig.~\ref{fig:schematic}(d)]. The $m$-walker function $D_\pi$ is the probability that the walk fits
inside $A$, i.e., the average of $\max(1-\mathrm{span},0)$, where $\mathrm{span}=\max_jy_j-\min_jy_j$ is the
extent of the walk, with $y_j$ the positions of the correlators along the trace (End Matter); for $m=1$
it reduces to $D_2$. The weights are overlaps of non-orthogonal
states, i.e., quasi-probabilities, and can be negative: for $2m=4$ they are $1$ for the two
non-crossing pairings and $-\frac13$ for the crossed one, so that, with the paths of
Fig.~\ref{fig:schematic}(d),
\begin{equation}
	\label{eq:D4-paths}
	D_4=2D_{(12)(34)}-\tfrac13D_{(13)(24)}+D_R,
\end{equation}
where $D_{(12)(34)}=\langle\max(1-\mathrm{span}\{0,\eta,\zeta\},0)\rangle$ and
$D_{(13)(24)}=\langle\max(1-|\eta|-|\zeta|,0)\rangle$, with $\langle\cdot\rangle$ the average over the jumps
$\eta,\zeta$, and $D_R$ is the connected cluster discussed below (End Matter). The weights for $2m=6$ are shown in Fig.~\ref{fig:schematic}(c).

The connected clusters---e.g., the term $D_R$ of $D_4$, i.e., the integral of the remainder
$R_4=F_4-\sum_\pi w_\pi e^{-\frac23\tau\sum k_{ij}^2}$---describe correlators that have not organized
into freely diffusing pairs. They matter at small $\tau$ but decay faster: $D_R\propto\tau^{-3/2}$,
whereas $D_4\propto\tau^{-1}$. At large $\tau$, $D_{2m}$ is dominated by the $m$-walker terms,
$D_\pi\simeq(2\pi\tilde\sigma^2)^{-m/2}V_\pi$, with $V_\pi=\int d^m\eta\max(1-\mathrm{span},0)$, so that
\begin{equation}
	\label{eq:cm}
	D_{2m}\simeq c_{2m}\,\tau^{-m/2},\qquad c_{2m}=\Big(\frac{3}{8\pi}\Big)^{m/2}\sum_\pi w_\pi V_\pi .
\end{equation}
[dotted lines in Fig.~\ref{fig:Dn}]. We obtain $c_2=\sqrt{3/(8\pi)}$, $c_4=2/(3\pi)$, $c_6=\frac{37}{9}(\frac{3}{8\pi})^{3/2}\simeq0.170$, and
$c_8\simeq0.161$; for $2m=6$ the volumes are $1,\frac23,\frac12,\frac12$ for pairings with zero to
three crossings. The first correction to $D_6$ comes from a walker times a connected
four-correlator cluster and equals $\frac{20}{3}\sqrt{3/(8\pi\tau)}\,D_R(\tau)\propto\tau^{-2}$ (End Matter).
The exact $D_4$ agrees with the data within $1\%$, and these terms describe $D_6$ within the errors
for $\tau\gtrsim1.5$, below which the connected six-correlator cluster contributes
[Fig.~\ref{fig:Dn}(b)]. Altogether, Eq.~\eqref{eq:S} gives the large-$\tau$ expansion~\eqref{eq:S-late} [lines in Fig.~\ref{fig:entropy}],
whose leading terms are $\frac12\sqrt{3/(8\pi\tau)}+1/(18\pi\tau)$. The entropy approaches its
volume-law value $\ell\ln2$ as $\tau^{-1/2}$, with an amplitude fixed by a single walker, while the
multi-walker clusters determine the subleading terms. In Fig.~\ref{fig:entropy} the single-walker
term alone overestimates the entropy, and $D_4$ accounts for most of the difference. The higher
terms $D_{2m}$ can in principle be computed in the same way, from the $m$-walker functions and the
connected clusters; including $D_6$ and the asymptotic $D_8$ reproduces the corrections beyond $D_2$
within $2\%$ for $\tau\ge1$.

\paragraph*{Multipartite correlations.}
The clusters generate genuinely multipartite correlations. In the $n$-partite information of
adjacent intervals, $I_n=\sum_{Y}(-1)^{|Y|+1}S_Y$, with $Y$ the nonempty subsets of
$\{A_1,\dots,A_n\}$~\cite{carollo2022entangled,SM}, only configurations that touch all the intervals survive.
A pair touches at most two, so that $I_3=0$ for independent pairs, as for ballistic
quasiparticles~\cite{carollo2022entangled}, whereas a cluster of $2m$ correlators touches up to $2m$.
Indeed, $I_3$, $I_4$ and $I_5$ are extensive and obey diffusive scaling [inset of
Fig.~\ref{fig:entropy}]. 

\paragraph*{Conclusions.}
We showed that the moment dynamics of the $\nu$-QSSEP is an exactly solvable spin problem, whose
diffusive limit is a rational Gaudin model. The entanglement entropy decomposes into clusters of
correlators: pairs are diffusing quasiparticles, and clusters of pairs enter with weights fixed by
the fermionic trace. This generalizes the quasiparticle picture to stochastic diffusive dynamics and
gives rise to genuinely multipartite correlations. Several directions are open: a proof of the $su(\nu)$ Gaudin structure for general $\nu$, the
computation of the connected clusters from the Bethe ansatz, the extension to other initial states and to the full counting statistics,
and a proof of the integrability of the QSSEP limit
$\nu\to\infty$~\cite{bernard2019open,bernard2021entanglement}. 

\begin{acknowledgments}
I thank P.~Calabrese, A.~Russotto and F.~Ares for collaboration on a related project and for useful comments on the manuscript. Large parts of the
analytical derivations, of the numerical checks, and of the preparation of the manuscript were carried out
with the assistance of Claude (Anthropic), an AI model; all the results were checked by the author, who
takes full responsibility for the content. I have been supported by the project “Artificially devised many-body quantum dynamics in low 
dimensions - ManyQLowD” funded by the MIUR Progetti di Ricerca di Rilevante Interesse Nazionale (PRIN) Bando 2022 - grant 2022R35ZBF. This article is based upon work from COST Action “Many-body Open Quantum Systems” (QOpen) CA24109 supported by COST (European Cooperation in Science and Technology). I 
gratefully acknowledge support from the 
Simons Center for Geometry and Physics, Stony Brook University, at which some or all of the 
research for this paper was performed during the Program ``Complexity, information, and tractable simulations of quantum many-body dynamics''
\end{acknowledgments}


\bibliography{nuqssep}

\section*{End Matter}

\paragraph*{Appendix A: Symmetric frame.}
\label{app:frame}
In the Fourier representation of Eq.~\eqref{eq:model} the whole phase $e^{-ik}$ sits on the bond that
crosses the unit cell, $\omega_{\nu-1}(k)=e^{-ik}$, whereas $\omega_\rho=1$ on the other $\nu-1$ bonds. Only the
product of the phases around the cell, i.e., the flux $k$, is gauge invariant. The momentum-dependent
gauge transformation $c_k\to V_kc_k$, with $V_k=e^{-ikD}$ and $D=\mathrm{diag}(0,1,\dots,\nu-1)/\nu$, maps
$h_k\to V_kh_kV_k^\dagger$ and multiplies the hopping $E_{\rho+1,\rho}$ by
$e^{-ik(D_{\rho+1,\rho+1}-D_{\rho\rho})}$. This is $e^{-ik/\nu}$ for $\rho=0,\dots,\nu-2$, and
$e^{ik(\nu-1)/\nu}$ for the bond that crosses the cell, whose phase thus becomes $e^{-ik}e^{ik(\nu-1)/\nu}=e^{-ik/\nu}$:
every bond carries the same phase $e^{-ik/\nu}$, and the flux is unchanged. On the correlators,
$G_{kk}\to V_kG_{kk}V_k^\dagger$, i.e., $\ket{G_{kk}}\to e^{-ik\,\mathcal{D}}\ket{G_{kk}}$, with
$\mathcal{D}=D\otimes1-1\otimes D^T$, i.e., $\mathcal{D}\ket{G}=\ket{[D,G]}$, by $e^{X}Ge^{-X}=e^{\mathrm{ad}_X}G$. Since $V_k$ is diagonal, the densities $G^{\rho\rho}_{kk}$, and in particular the traces of the
blocks, are unchanged, while the coherences $G^{\rho\sigma}_{kk}$ acquire the phases
$e^{-ik(\rho-\sigma)/\nu}$. For $\nu=2$, $\mathcal{D}=-s^z/2$, and the transformation reduces to the phases
$e^{\mp ik_j/2}$ in Eq.~\eqref{eq:dictionary}. The N\'eel initial state $G_{kk}=E_{00}$ is diagonal, hence invariant. In the cyclic trace, instead,
the transformations of neighbouring correlators do not cancel exactly, but leave the diagonal
matrices $V_{k_j}V^\dagger_{k_{j+1}}=e^{i(k_{j+1}-k_j)D}=1+O(k_{ij})$. Unlike the $O(k^2)$ terms of the generator,
which act for a time $\gamma t\sim\ell^2$ and build up $H_{\rm eff}$, these corrections are not multiplied by
$\gamma t$: they change the moments by $O(1/\ell)$, which vanishes in the scaling limit.

\paragraph*{Appendix B: Effective generator for $\nu\ge3$.}
\label{app:Heff-nu}
In the symmetric frame every bond carries the phase $e^{-ik/\nu}$, and grouping the terms of
$\mathcal{L}_n$ bond by bond gives
\begin{equation}
	\label{eq:EM-L}
	\mathcal{L}_n=-\frac12\sum_{\rho=0}^{\nu-1}\big(\mathcal{A}_\rho\mathcal{A}_\rho^\dagger+\mathcal{A}_\rho^\dagger\mathcal{A}_\rho\big),\qquad
	\mathcal{A}_\rho=\sum_{j=1}^ne^{-ik_j/\nu}x^\rho_j ,
\end{equation}
where $x^\rho_j$ is the commutator with $E_{\rho+1,\rho}$ acting on correlator $j$. At equal momenta
$\mathcal{A}_\rho\to X_\rho=\sum_jx^\rho_j$, and $H_0=-\frac12\sum_\rho(X_\rho X_\rho^\dagger+X_\rho^\dagger X_\rho)$.
Its zero modes $\ket\Sigma$, with projector $P$, satisfy $X_\rho\ket\Sigma=X^\dagger_\rho\ket\Sigma=0$ for
all $\rho$; for $\nu=2,3$ they are the $su(\nu)$ singlets~\cite{SM}. With $K_\rho=\sum_jk_jx^\rho_j$ and
$K_{2,\rho}=\sum_jk_j^2x^\rho_j$, $\mathcal{A}_\rho=X_\rho-\frac{i}{\nu}K_\rho-\frac{1}{2\nu^2}K_{2,\rho}+O(k^3)$, so
that $\mathcal{L}_n=H_0+V_1+V_2+O(k^3)$, with (dropping the bond index)
\begin{equation}
	\label{eq:EM-V}
	\begin{aligned}
	V_1&=-\frac{i}{2\nu}\sum_\rho\big(XK^\dagger-KX^\dagger-X^\dagger K+K^\dagger X\big),\\
	V_2&=-\frac{1}{2\nu^2}\sum_\rho\Big[KK^\dagger+K^\dagger K-\tfrac12\big(XK_2^\dagger+K_2X^\dagger+{\rm h.c.}\big)\Big].
	\end{aligned}
\end{equation}
\emph{The linear term drops out.} On a zero mode only the terms with $X$ or $X^\dagger$ on the left
survive, and $[X_\rho,K_\rho^\dagger]=-[X_\rho^\dagger,K_\rho]=\sum_jk_jh^\rho_j$, with $h^\rho_j$ the commutator
with $E_{\rho+1,\rho+1}-E_{\rho\rho}$. Hence
\begin{equation}
	V_1\ket\Sigma=-\frac{i}{\nu}\sum_jk_j\Big(\sum_{\rho=0}^{\nu-1}h^\rho\Big)_j\ket\Sigma=0,
\end{equation}
because $\sum_\rho(E_{\rho+1,\rho+1}-E_{\rho\rho})$ telescopes to zero around the unit cell. Since $V_1$ is
Hermitian, $PV_1=V_1P=0$: $V_1$ contributes neither at first nor at second order, and
$H_{\rm eff}=\gamma PV_2P+O(k^3)$. In the original frame, where the whole phase sits on one bond, $V_1P\ne0$,
and the same $H_{\rm eff}$ is recovered only after adding the second-order term $-(1-\frac1\nu)PV_2P$.

\emph{The quadratic term.} In $V_2$ the terms containing $X$ or $X^\dagger$ have vanishing projection,
so that $PV_2P=-\frac{1}{2\nu^2}\sum_\rho P(K_\rho K_\rho^\dagger+K_\rho^\dagger K_\rho)P$. Writing $x^\rho=T^{(\rho)x}-iT^{(\rho)y}$ in
terms of two of the $su(\nu)$ generators $T^a$ (commutators with $\lambda^a/2$, $\lambda^a$ the
generalized Gell-Mann matrices), $KK^\dagger+K^\dagger K=2\sum_{jl}k_jk_l(T^{(\rho)x}_jT^{(\rho)x}_l+T^{(\rho)y}_jT^{(\rho)y}_l)$.
The Wigner--Eckart theorem for the singlets, $PT^a_jT^b_lP=\frac{\delta_{ab}}{\nu^2-1}PT_j\cdot T_lP$, then gives
the same contribution $-\frac{2}{\nu^2(\nu^2-1)}P(\sum_jk_jT_j)^2P$ for every bond, and summing over the
$\nu$ bonds yields Eq.~\eqref{eq:Heff-nu}. The factor $1/\nu$ thus arises because each bond carries
only the fraction $k/\nu$ of the flux. For $\nu=2,3,4$ this gives $\frac{\gamma}{3},\frac{\gamma}{12},\frac{\gamma}{30}$
and reproduces the exact small-momentum spectrum of $\mathcal{L}_n$ (e.g., all the $24$ slow modes for
$\nu=4$, $n=4$). 

\paragraph*{Appendix C: Pairing weights and $D_4$.}
\label{app:D4}
\emph{Weights.} Since each pair singlet is annihilated by $\vec s_i+\vec s_j$, $\ket\pi$ is annihilated by the
total spin, so that $P\ket\pi=\ket\pi$; likewise $P\ket{R^{(2m)}}=\ket{R^{(2m)}}$. In the definition of $w_\pi$ we can
thus replace $\ket v$ by $\ket0^{\otimes2m}$: $w_\pi=\langle R^{(2m)}|\pi\rangle\langle\pi|0^{\otimes2m}\rangle/\langle R^{(2m)}|0^{\otimes2m}\rangle$.
We use Cartesian components: the traceless part of a correlator is $\vec a\cdot\vec\sigma$, with basis
states $\ket a\leftrightarrow\sigma^a/\sqrt2$ ($a=x,y,z$) on which the spins act as rotations, and $\ket0=\ket z$. The pair
singlet is the scalar product, $\ket S=3^{-1/2}\sum_a\ket a\ket a$, so that
$\ket\pi=3^{-m/2}\sum_{\{a\}}\prod_{(ij)\in\pi}\delta_{a_ia_j}\ket{a_1}\cdots\ket{a_{2m}}$, and the trace vector maps
$\ket{G_1}\otimes\cdots\otimes\ket{G_{2m}}$ to $\Tr(G_1\cdots G_{2m})$. Hence $\langle\pi|0^{\otimes2m}\rangle=3^{-m/2}$ for every
pairing, $\langle R^{(2m)}|0^{\otimes2m}\rangle=2^{-m}\Tr[(\sigma^z)^{2m}]=2^{1-m}$, and
\begin{equation}
	\label{eq:EM-wpi}
	w_\pi=\frac{1}{2\cdot3^m}\sum_{a_1,\dots,a_{2m}}\Tr\big(\sigma^{a_1}\sigma^{a_2}\cdots\sigma^{a_{2m}}\big)\prod_{(ij)\in\pi}\delta_{a_ia_j}.
\end{equation}
A non-crossing pairing always contains an adjacent pair, which contracts as $\sum_a\sigma^a\sigma^a=3$;
removing the pairs one by one gives $3^m\Tr\openone=2\cdot3^m$, i.e., $w_\pi=1$. A crossing gives instead $\sum_a\sigma^aX\sigma^a=-X$ for traceless $X$: for $2m=4$,
$\sum_{ab}\Tr(\sigma^a\sigma^b\sigma^a\sigma^b)=-6$, so that $w_{(13)(24)}=-\frac13$. The weights are, however, not powers of
$-\frac13$: for $2m=6$ they are $1,-\frac13,\frac19,\frac59$ for zero to three crossings
[Fig.~\ref{fig:schematic}(c)], and for $2m=8$ pairings with the same number of crossings have different
weights. The sum over all the pairings is a Wick average over a three-dimensional Gaussian vector
$\vec x$ with $\langle x_ax_b\rangle=\delta_{ab}$. Since $(\vec x\cdot\vec\sigma)^2=|\vec x|^2$,
\begin{equation}
	\label{eq:EM-sumrule}
	\sum_\pi w_\pi=\frac{\langle\Tr(\vec x\cdot\vec\sigma)^{2m}\rangle}{2\cdot3^m}=\frac{\langle|\vec x|^{2m}\rangle}{3^m}=\frac{(2m+1)!!}{3^m}.
\end{equation}

\emph{Walker functions.} The averages in Eq.~\eqref{eq:D4-paths} are elementary. The non-crossing pairings give
$D_{(12)(34)}=D_{(14)(23)}=\int_0^1dx\,\Pi(x)^2$, with $\Pi(x)=\frac12[\mathrm{Erf}\frac{x}{\sqrt2\tilde\sigma}+\mathrm{Erf}\frac{1-x}{\sqrt2\tilde\sigma}]$ the
probability that one walker starting at $x$ stays in $A$, and the crossed pairing gives
\begin{equation}
	D_{(13)(24)}=\int_0^1ds\,(1-s)\frac{2}{\sqrt\pi\tilde\sigma}e^{-s^2/4\tilde\sigma^2}\mathrm{Erf}\frac{s}{2\tilde\sigma},
\end{equation}
the probability that the stacked path of span $|\eta|+|\zeta|$ fits in $A$ [Fig.~\ref{fig:schematic}(d)];
here $\tilde\sigma^2=\frac43\tau$. The connected term is
$D_R=\int\frac{d^3k}{(2\pi)^3}R_4\prod_{j=1}^4g(k_j-k_{j-1})$, where
$R_4=F_4-\sum_\pi w_\pi e^{-\frac23\tau\sum_{(ij)\in\pi}k_{ij}^2}$ vanishes on the three manifolds of pairwise equal
momenta; $F_4(k;0)=1$ gives $R_4(k;0)=1-2+\frac13=-\frac23$. It is computed from a contour representation of $F_4$, and
decays as $D_R\tau^{3/2}\simeq-0.008$ for $\tau\gtrsim20$, faster than $D_4\simeq\frac{2}{3\pi\tau}$.

\paragraph*{Appendix D: Multi-walker functions, $c_{2m}$ and $D_6$.}
\label{app:D6}
For a pairing $\pi$ of $2m$ correlators, the integrals over the centre-of-mass momenta of the pairs
fix the displacements along the trace, $\Delta_i=-\Delta_j=\eta_{ij}$ for $(ij)\in\pi$, with
$\Delta_j=x_j-x_{j+1}$. Hence
\begin{equation}
	\label{eq:EM-Dpi}
	D_\pi=\int d^m\eta\prod_{(ij)\in\pi}G(\eta_{ij})\,\max\big(1-\mathrm{span}\{y_1,\dots,y_{2m}\},0\big),
\end{equation}
with $y_j=-\sum_{l<j}\Delta_l$ and $G$ the Gaussian of variance $\tilde\sigma^2$. The factor $\max(1-\mathrm{span},0)$ is
the fraction of starting points $x_1\in A$ for which the whole walk fits inside $A$. Since the span is homogeneous
of degree one in the $\eta$'s, the radial integral is elementary.

\emph{Large-$\tau$ amplitudes.} The region where $\mathrm{span}<1$ is bounded, so that at large $\tau$ the
Gaussians can be replaced by their value at the origin: $D_\pi\simeq(2\pi\tilde\sigma^2)^{-m/2}V_\pi$, with
$V_\pi=\int d^m\eta\,\max(1-\mathrm{span},0)=\mathrm{Vol}\{\mathrm{span}\le1\}/(m+1)$, where the last equality follows from the
homogeneity of the span. With $\tilde\sigma^2=\frac43\tau$ this gives Eq.~\eqref{eq:cm}. For $m=1$, $V=1$ and
$c_2=\sqrt{3/(8\pi)}$. For $2m=4$, $V_\pi=1$ for the non-crossing pairings (the region
$\mathrm{span}\{0,\eta,\zeta\}\le1$ is a hexagon of area $3$) and $V_\pi=\frac23$ for the crossed one
($|\eta|+|\zeta|\le1$ has area $2$), so that $c_4=\frac{3}{8\pi}(2-\frac13\cdot\frac23)=\frac{2}{3\pi}$. For $2m=6$,
$V_\pi=1,\frac23,\frac12,\frac12$ for pairings with zero to three crossings, and $c_6=\frac{37}{9}(\frac{3}{8\pi})^{3/2}$; the
$105$ pairings of $2m=8$ give $c_8\simeq0.161$.

\emph{Beyond the walkers.}
\begin{equation}
	\label{eq:EM-D6}
	D_6=\sum_\pi w_\pi D_\pi+\sum_{(ij)}T_{(ij)}+D_{R_6},
\end{equation}
where $T_{(ij)}$ is a walker formed by the pair $(ij)$ times a connected cluster of the other four
correlators, whose remainder equals $R_4$ for adjacent pairs, $-\frac13R_4$ for next-nearest ones, and
has the same integral as $R_4$ for opposite ones. At large $\tau$ the walker integral gives a
geometric factor $1$ for adjacent pairs and $\frac23$ otherwise, so that
$\sum_{(ij)}T_{(ij)}\simeq\frac{20}{3}\sqrt{3/(8\pi\tau)}\,D_R$, with $\frac{20}{3}=6+3\cdot\frac23-6\cdot\frac13\cdot\frac23$;
the exact sum is $0.91$, $0.95$, $0.98$ times this at $\tau=0.5,1,2$. The connected six-correlator term
$D_{R_6}=O(\tau^{-5/2})$ is not computed; from the numerics it is $9\%$ of $D_6$ at $\tau=0.5$, $2\%$ at
$\tau=1$, and below $0.3\%$ for $\tau\ge2$.

\paragraph*{Appendix E: Numerical method.}
\label{app:num}
We evolve each momentum sector with the exact exponential of $h_k$ over a time step $dt$, with
independent Gaussian increments of variance $dt$, and obtain $S_A$ and $\Tr(G_A^n)$, $n\le6$, from the
eigenvalues of $G_A$. From Eq.~\eqref{eq:Mn},
$D_2=4\langle\Tr G_A^2\rangle/\ell-1$, $D_4=16\langle\Tr G_A^4\rangle/\ell-1-6D_2$, and
$D_6=64\langle\Tr G_A^6\rangle/\ell-1-15D_2-15D_4$, while the odd moments,
$8\langle\Tr G_A^3\rangle/\ell=1+3D_2$ and $32\langle\Tr G_A^5\rangle/\ell=1+10D_2+5D_4$, are used as a
check. For $dt=0.1$ the $D_{2m}$ are overestimated by $1$--$3\%$, whereas $dt=0.05$ and $0.025$ agree
within the errors; finite-$\ell$ corrections are negligible already for $\ell=20$. We used
$\ell=20,40,80$, $L=400$--$1600$, and $10^3$--$2\times10^4$ realizations.

\clearpage
\onecolumngrid
\setcounter{equation}{0}
\setcounter{figure}{0}
\setcounter{table}{0}
\setcounter{section}{0}
\setcounter{secnumdepth}{2}
\renewcommand{\theequation}{S\arabic{equation}}
\renewcommand{\thefigure}{S\arabic{figure}}
\renewcommand{\thetable}{S\arabic{table}}
\renewcommand{\thesection}{S\arabic{section}}
\renewcommand{\thesubsection}{\thesection.\arabic{subsection}}

\begin{center}
{\large\bf Supplemental Material for\\[2pt] ``When quasiparticles are not enough: Emergent integrability and exact entanglement dynamics in noisy fermions''}\\[6pt]
Vincenzo Alba
\end{center}
\vspace{1em}
We use the notation of the main text. Equations, figures and sections of the main text and of its
End Matter are referred to as, e.g., Eq.~\eqref{eq:Ln} or Fig.~\ref{fig:schematic}; those of this
Supplemental Material carry the prefix S. The content is organized as follows. In
Sec.~\ref{sec:S-moments} we derive the generator of the noise-averaged moments. In
Sec.~\ref{sec:S-spin} we derive its spin-$1$ representation for $\nu=2$, and in
Sec.~\ref{sec:S-spectrum} its exact spectrum for $n\le4$ correlators. Sec.~\ref{sec:S-diffusive}
contains the diffusive limit and the Gaudin structure for $\nu=2$, and Sec.~\ref{sec:S-bethe} the
solution of the Bethe equations. Sec.~\ref{sec:S-multi} deals with the multipartite information,
and Sec.~\ref{sec:S-nu} is devoted to $\nu\ge3$.

\section{Moment dynamics}
\label{sec:S-moments}

\paragraph{Momentum representation.}
With $c_{\nu n+\rho}=N^{-1/2}\sum_ke^{ikn}c_{k,\rho}$, $N=L/\nu$, $k\in\frac{2\pi}{N}\{0,\dots,N-1\}$, the
stochastic Hamiltonian~\eqref{eq:model} becomes $dH_t=\sqrt\gamma\sum_kc_k^\dagger h_kc_k$, with
\begin{equation}
	\label{eq:S-hk}
	h_k=\sum_{\rho=0}^{\nu-1}\Big(\omega_\rho(k)\,dW^\rho_t\,E_{\rho+1,\rho}+\mathrm{h.c.}\Big),
	\qquad \omega_\rho(k)=1\ (\rho<\nu-1),\quad \omega_{\nu-1}(k)=e^{-ik},
\end{equation}
where $(E_{\rho\sigma})_{ab}=\delta_{a\rho}\delta_{b\sigma}$ and the indices are taken modulo $\nu$; only the bond
that crosses the unit cell carries a phase. With $dW^\rho_t=(dX^\rho_x+i\,dX^\rho_y)/\sqrt2$ and
$dX^\rho_adX^\sigma_b=\delta_{\rho\sigma}\delta_{ab}dt$, $h_k=\sum_{\rho,a}dX^\rho_a\,H_{\rho a}(k)$, with
$H_{\rho x}=(\omega_\rho E_{\rho+1,\rho}+\mathrm{h.c.})/\sqrt2$ and $H_{\rho y}=(i\,\omega_\rho E_{\rho+1,\rho}+\mathrm{h.c.})/\sqrt2$.
For $\nu=2$,
\begin{equation}
	\label{eq:S-H-alpha}
	H_{0x}=\frac{\sigma^x}{\sqrt2},\quad H_{0y}=\frac{\sigma^y}{\sqrt2},\quad
	H_{1x}(k)=\frac{1}{\sqrt{2}}\,e^{-ik\sigma^z/2}\sigma^x e^{ik\sigma^z/2},\quad
	H_{1y}(k)=-\frac{1}{\sqrt{2}}\,e^{-ik\sigma^z/2}\sigma^y e^{ik\sigma^z/2},
\end{equation}
where we identify the unit-cell site $0$ ($1$) with $\sigma^z=+1$ ($-1$).

\paragraph{Derivation of Eq.~\eqref{eq:Ln}.}
During $dt$ each momentum sector evolves with $U_k=e^{-i\sqrt\gamma h_k}$, and for translation-invariant
states the diagonal blocks transform as $G_{kk}\to U_kG_{kk}U_k^\dagger$. Expanding to second order and
using the It\^o rule gives Eq.~\eqref{eq:sde},
\begin{equation}
	dG_{kk}=-i\sqrt{\gamma}\sum_{\rho,a}dX^\rho_a\,\mathrm{ad}_{H_{\rho a}(k)}(G_{kk})
	-\frac{\gamma}{2}\sum_{\rho,a}\mathrm{ad}^2_{H_{\rho a}(k)}(G_{kk})\,dt,\qquad \mathrm{ad}_A(X)=AX-XA .
\end{equation}
The noise acts on each correlator through the adjoint action only. For the product of $n$
correlators,
\begin{equation}
	d\Big(\bigotimes_{j=1}^nG_{k_jk_j}\Big)=\sum_j dG_{k_jk_j}\otimes\Big(\bigotimes_{l\ne j}G_{k_lk_l}\Big)
	+\sum_{j<l}dG_{k_jk_j}\otimes dG_{k_lk_l}\otimes\Big(\bigotimes_{m\ne j,l}G_{k_mk_m}\Big).
\end{equation}
After the average the terms linear in $dX^\rho_a$ vanish. Denoting by
$\mathcal{H}^{(j)}_{\rho a}=\mathrm{ad}_{H_{\rho a}(k_j)}$ the action on correlator $j$, the first sum gives
$-\frac{\gamma}{2}\sum_{\rho,a}\sum_j(\mathcal{H}^{(j)}_{\rho a})^2$, and the cross terms give
$-\gamma\sum_{\rho,a}\mathcal{H}^{(j)}_{\rho a}\mathcal{H}^{(l)}_{\rho a}$, since the same increments act on all the
correlators. The two contributions combine into the perfect square of Eq.~\eqref{eq:Ln}: each
independent noise component contributes the square of its collective generator, and $\mathcal{L}_n$ is the
generator of the Brownian motion of the unitaries $U_{k_j}$ on $n$ copies of the space of $\nu\times\nu$
matrices. Since $\mathrm{ad}_H$ is Hermitian with respect to the Hilbert--Schmidt inner product,
$\mathcal{L}_n\le0$, and its zero modes are annihilated by all the collective generators. For off-diagonal
correlators $G_{kq}$ the same derivation applies with $\mathrm{ad}_{H(k)}$ replaced by
$H(k)\otimes\openone-\openone\otimes H(q)^T$.

\paragraph{Bond form.}
Let $x^\rho_j$ be the commutator with $E_{\rho+1,\rho}$ acting on correlator $j$, so that $(x^\rho_j)^\dagger$ is the
commutator with $E_{\rho,\rho+1}$. Grouping the terms of Eq.~\eqref{eq:Ln} bond by bond,
\begin{equation}
	\label{eq:S-L-bond}
	\mathcal{L}_n=-\frac12\sum_{\rho=0}^{\nu-1}\big(\mathcal{A}_\rho\mathcal{A}^\dagger_\rho+\mathcal{A}^\dagger_\rho\mathcal{A}_\rho\big),\qquad
	\mathcal{A}_\rho=\sum_{j=1}^n\omega_\rho(k_j)\,x^\rho_j ,
\end{equation}
which follows from $(\sum_j\mathcal{H}^{(j)}_{\rho x})^2+(\sum_j\mathcal{H}^{(j)}_{\rho y})^2=\mathcal{A}_\rho\mathcal{A}_\rho^\dagger+\mathcal{A}_\rho^\dagger\mathcal{A}_\rho$. The
diagonal terms $j=l$ give the single-correlator generator, while the terms $j\ne l$ carry the phases
$\omega_\rho(k_j)\bar\omega_\rho(k_l)$, i.e., $e^{-i(k_j-k_l)}$ on the bond that crosses the cell. In the symmetric
frame (End Matter) every bond carries $\omega_\rho=e^{-ik/\nu}$.

\paragraph{Conservation laws.}
Each correlator decomposes as $\nu\otimes\bar\nu=\mathbf{1}\oplus\mathbf{adj}$ under the adjoint action: the
identity (the total density of the momentum mode) is annihilated by all the commutators, and the
$\nu^2-1$ traceless matrices form the adjoint representation. The local Casimirs therefore commute
with $\mathcal{L}_n$, and the number of correlators in the adjoint representation is conserved. The
phase invariance of the noise, $dW^\rho\to e^{i\phi_\rho}dW^\rho$, implies the conservation of the
charges $Q_\rho=\sum_j\mathrm{ad}(E_{\rho\rho})_j$, which count the row minus the column indices equal to $\rho$,
summed over the correlators. The N\'eel state, and the trace vector $\ket{R}$ that defines
the cyclic trace in Eq.~\eqref{eq:trace-blocks}, belong to the sector $Q_\rho=0$. For $\nu=2$ this is the sector with as
many coherences $E_{01}$ as $E_{10}$ (i.e., $m_j=+1$ as $m_j=-1$), whose dimension is
\begin{equation}
	\label{eq:S-dim}
	\dim\mathcal{L}_n=\sum_{p=0}^{\lfloor n/2\rfloor}\frac{n!}{p!\,p!\,(n-2p)!}\,2^{n-2p}=\binom{2n}{n}.
\end{equation}

\section{Spin-1 representation for $\nu=2$}
\label{sec:S-spin}

\paragraph{Spin operators.}
For $\nu=2$ we define on each correlator $s^a_j=\mathrm{ad}_{\sigma^a/2}$, $a=x,y,z$. Since $\mathrm{ad}$ is a
Lie-algebra homomorphism, the $s^a_j$ obey the $su(2)$ algebra; the identity is a singlet and the
traceless matrices form a spin $1$. The dictionary between the matrix units and the spin states,
including the phases of the symmetric frame, is Eq.~\eqref{eq:dictionary}. With this identification
$\mathcal{L}_n$ is exactly unitarily equivalent to the spin Hamiltonian derived below, which we checked
numerically to machine precision for $n\le3$ and random momenta.

\paragraph{Two Casimirs.}
From Eq.~\eqref{eq:S-H-alpha}, conjugation by $e^{-ik\sigma^z/2}$ inside $\mathrm{ad}$ is implemented on the
vectorized space by $e^{-iks^z}$. Hence
\begin{equation}
	\mathcal{H}^{(j)}_{0x}=\sqrt{2}\,s^x_j,\quad \mathcal{H}^{(j)}_{0y}=\sqrt{2}\,s^y_j,\quad
	\mathcal{H}^{(j)}_{1x}=\sqrt{2}\,\tilde{s}^x_j,\quad \mathcal{H}^{(j)}_{1y}=-\sqrt{2}\,\tilde{s}^y_j,\qquad
	\tilde{s}^a_j=e^{-ik_js^z_j}\,s^a_j\,e^{ik_js^z_j}.
\end{equation}
With $\vec S=\sum_j\vec s_j$, $K=\sum_jk_js^z_j$ and $\tilde{\vec S}=e^{-iK}\vec Se^{iK}$,
\begin{equation}
	\mathcal{L}_n=-\big(S_x^2+S_y^2\big)-\big(\tilde{S}_x^2+\tilde{S}_y^2\big)
	\;\;\xrightarrow{\;S^z=0\;}\;\;
	-\vec{S}^2-\tilde{\vec{S}}^2,
\end{equation}
which is Eq.~\eqref{eq:two-casimirs}; we used $\tilde S^z=S^z$. At equal momenta $\mathcal{L}_n=-2\vec S^2$.

\paragraph{Block structure and XXZ form.}
The local Casimir $\vec s_j^{\,2}\in\{0,2\}$ commutes with $\mathcal{L}_n$, so that $\mathcal{L}_n$ is block diagonal
in the set $T$ of correlators in the triplet, and the correlators in the singlet drop out:
\begin{equation}
	\label{eq:S-blocks}
	\mathcal{L}_n=\bigoplus_{T\subseteq\{1,\dots,n\}}\mathcal{L}_T,\qquad
	\binom{2n}{n}=\sum_{m=0}^n\binom{n}{m}\,d_m,
\end{equation}
with $d_m=1,1,3,7,19,51,\dots$ the dimension of the $S^z=0$ sector of $m$ spins $1$. Using
$\vec s_i\cdot\vec s_j=s^z_is^z_j+\frac12(s^+_is^-_j+s^-_is^+_j)$, $e^{-iks^z}s^\pm e^{iks^z}=e^{\mp ik}s^\pm$, and
$1+e^{i\theta}=2\cos(\theta/2)\,e^{i\theta/2}$, the phases $e^{\pm ik_{ij}/2}$ are removed by $W=e^{iK/2}$, which
implements the symmetric frame, and
\begin{equation}
	\label{eq:S-HT}
	H_T\equiv W\mathcal{L}_TW^\dagger=-2\vec{S}^2+4\sum_{i<j\in T}\Big(1-\cos\frac{k_{ij}}{2}\Big)\big(s^x_is^x_j+s^y_is^y_j\big),
\end{equation}
which is Eq.~\eqref{eq:HT}. Below we use $c_{ij}\equiv\cos(k_{ij}/2)$.

\paragraph{Hopping form.}
In the basis $\ket{\{m_j\}_{j\in T}}$ with $\sum_jm_j=0$, $H_T$ is a real symmetric hopping matrix,
\begin{equation}
	\label{eq:S-hopping}
	\langle\{m\}|H_T|\{m\}\rangle=-4|T|-4\sum_{i<j\in T}m_im_j,\qquad
	\langle\dots m_i\!+\!1\dots m_j\!-\!1\dots|H_T|\dots m_i\dots m_j\dots\rangle=-4c_{ij},
\end{equation}
where all the allowed moves have the same amplitude, because $s^+s^-$ has matrix elements
$\sqrt2\cdot\sqrt2=2$ for spin $1$.

\paragraph{Symmetries.}
Besides $S^z$ and $T$, $H_T$ commutes with the spin flip $F:\ket{\{m_j\}}\to\ket{\{-m_j\}}$, $F^2=1$. In
the original basis $F$ is the momentum-dressed exchange of the two indices of each correlator: with
$z_j=e^{ik_j}$ it maps $\ket{E_{01}}_i\ket{E_{10}}_j\to(z_i/z_j)\ket{E_{10}}_i\ket{E_{01}}_j$ and leaves $E_{00}$ and $E_{11}$ invariant.
The eigenstates have parity $\eta=\pm1$; on a block $T$, $F$ acts on the total-spin states $\ket{S,0}$ as
$(-1)^{S+|T|}$. For equal momenta $H_T$ is also invariant under the permutations of $T$, and in general
under the permutations that preserve the distances $|k_i-k_j|$, which produces degeneracies for
symmetric choices of the momenta.

\paragraph{Equal momenta.}
For $k_j=k$, $\mathcal{L}_n=-2\vec S^2$, with eigenvalues $-2j(j+1)$. Since $\mathbf1\oplus\mathbf3=\frac12\otimes\frac12$,
each correlator is equivalent to two spins $1/2$ (row and column index), and the sector $Q_\rho=0$
is the $S^z=0$ sector of $2n$ spins $1/2$. The multiplicity of total spin $j$ is
\begin{equation}
	\label{eq:S-mult}
	N_j=\binom{2n}{n-j}-\binom{2n}{n-j-1},\qquad j=0,\dots,n,
\end{equation}
the number of standard Young tableaux of shape $[n+j,n-j]$. The number of zero modes is the
Catalan number $C_n=N_0=\binom{2n}{n}/(n+1)$. For $n=4$ the eigenvalues $0,-4,-12,-24,-40$ have
multiplicities $14,28,20,7,1$ [Fig.~\ref{fig:schematic}(b)].

\section{Exact spectrum at finite momenta}
\label{sec:S-spectrum}

The blocks~\eqref{eq:S-blocks}, the parity $F$ and the hopping form~\eqref{eq:S-hopping} reduce the
eigenvalue problem to small real symmetric matrices. We use the parity-adapted states
\begin{equation}
	\label{eq:S-QF}
	\ket{Q^\eta_{ij}}=\frac{\ket{{+1}_i{-1}_j}+\eta\ket{{-1}_i{+1}_j}}{\sqrt2}\quad(i<j),\qquad
	\ket{F^\eta_I}=\frac{\ket{I}+\eta\ket{I^c}}{\sqrt2},
\end{equation}
where the other sites of $T$ are in $\ket0$, and $\ket{I}$ has $m=+1$ on $I$ and $m=-1$ on $T\setminus I$. We
quote $H_T/4$.

\paragraph{$|T|\le2$.}
$T=\emptyset$ gives the steady state, with $\varepsilon=0$, and $T=\{j\}$ gives $\ket{0_j}$, with
$\varepsilon=-4$. For $|T|=2$ the odd state $\ket{Q^-_{ij}}$ has $\varepsilon=-4$, and the even sector is
\begin{equation}
	\frac{H_T}{4}\Big|_{\eta=+}=
	\begin{pmatrix}-2&-\sqrt2c_{ij}\\-\sqrt2c_{ij}&-1\end{pmatrix}
	\quad\text{in the basis }(\ket{00},\ket{Q^+_{ij}}),
\end{equation}
with eigenvalues $\varepsilon_\pm=-6\pm2\sqrt{5+4\cos k_{ij}}$.

\paragraph{$|T|=3$.}
In the basis $(\ket{Q^-_{12}},\ket{Q^-_{13}},\ket{Q^-_{23}})$ the odd sector is
\begin{equation}
	\frac{H_T}{4}\Big|_{\eta=-}=
	\begin{pmatrix}-2&-c_{23}&c_{13}\\-c_{23}&-2&-c_{12}\\c_{13}&-c_{12}&-2\end{pmatrix}.
\end{equation}
Since $c_{12}^2+c_{13}^2+c_{23}^2-2c_{12}c_{13}c_{23}=1$ (the half-angles satisfy
$\theta_{13}=\theta_{12}+\theta_{23}$), the characteristic polynomial factorizes, giving
\begin{equation}
	\varepsilon=-12,\qquad \varepsilon_\pm=-6\pm2\Big[3+2\sum_{i<j}\cos k_{ij}\Big]^{1/2},
\end{equation}
with $\ket{\chi_{-12}}=\sum_{i<j}\sin\frac{k_{ij}}{2}\ket{Q^-_{ij}}$. In the basis
$(\ket{000},\ket{Q^+_{12}},\ket{Q^+_{13}},\ket{Q^+_{23}})$ the even sector is
\begin{equation}
	\label{eq:S-T3-even}
	\frac{H_T}{4}\Big|_{\eta=+}=
	\begin{pmatrix}
	-3&-\sqrt2c_{12}&-\sqrt2c_{13}&-\sqrt2c_{23}\\
	-\sqrt2c_{12}&-2&-c_{23}&-c_{13}\\
	-\sqrt2c_{13}&-c_{23}&-2&-c_{12}\\
	-\sqrt2c_{23}&-c_{13}&-c_{12}&-2
	\end{pmatrix},
\end{equation}
whose eigenvalues are the roots of a quartic: $\ket{0\cdots0}$ couples to $\ket{Q^+_{ij}}$ with $-\sqrt2c_{ij}$,
and two states $\ket{Q^+_{ij}},\ket{Q^+_{ik}}$ sharing one site couple with $-c_{jk}$.

\paragraph{$|T|=4$.}
The $19$ states split into $10$ even states $(\ket{0000},\ket{Q^+_{ij}},\ket{F^+_I})$ and $9$ odd states
$(\ket{Q^-_{ij}},\ket{F^-_I})$, with $I\in\{12,13,14\}$. In the basis
$(\ket{0000},\ket{Q^+_{12}},\ket{Q^+_{13}},\ket{Q^+_{14}},\ket{Q^+_{23}},\ket{Q^+_{24}},\ket{Q^+_{34}},\ket{F^+_{12}},\ket{F^+_{13}},\ket{F^+_{14}})$,
\begin{equation}
\frac{H_T}{4}\Big|_{\eta=+}=\left(\begin{smallmatrix}-4 & - \sqrt{2} c_{12} & - \sqrt{2} c_{13} & - \sqrt{2} c_{14} & - \sqrt{2} c_{23} & - \sqrt{2} c_{24} & - \sqrt{2} c_{34} & 0 & 0 & 0\\- \sqrt{2} c_{12} & -3 & - c_{23} & - c_{24} & - c_{13} & - c_{14} & 0 & 0 & - c_{34} & - c_{34}\\- \sqrt{2} c_{13} & - c_{23} & -3 & - c_{34} & - c_{12} & 0 & - c_{14} & - c_{24} & 0 & - c_{24}\\- \sqrt{2} c_{14} & - c_{24} & - c_{34} & -3 & 0 & - c_{12} & - c_{13} & - c_{23} & - c_{23} & 0\\- \sqrt{2} c_{23} & - c_{13} & - c_{12} & 0 & -3 & - c_{34} & - c_{24} & - c_{14} & - c_{14} & 0\\- \sqrt{2} c_{24} & - c_{14} & 0 & - c_{12} & - c_{34} & -3 & - c_{23} & - c_{13} & 0 & - c_{13}\\- \sqrt{2} c_{34} & 0 & - c_{14} & - c_{13} & - c_{24} & - c_{23} & -3 & 0 & - c_{12} & - c_{12}\\0 & 0 & - c_{24} & - c_{23} & - c_{14} & - c_{13} & 0 & -2 & 0 & 0\\0 & - c_{34} & 0 & - c_{23} & - c_{14} & 0 & - c_{12} & 0 & -2 & 0\\0 & - c_{34} & - c_{24} & 0 & 0 & - c_{13} & - c_{12} & 0 & 0 & -2\end{smallmatrix}\right),
\end{equation}
and, in the basis $(\ket{Q^-_{12}},\ket{Q^-_{13}},\ket{Q^-_{14}},\ket{Q^-_{23}},\ket{Q^-_{24}},\ket{Q^-_{34}},\ket{F^-_{12}},\ket{F^-_{13}},\ket{F^-_{14}})$,
\begin{equation}
\frac{H_T}{4}\Big|_{\eta=-}=\left(\begin{smallmatrix}-3 & - c_{23} & - c_{24} & c_{13} & c_{14} & 0 & 0 & - c_{34} & - c_{34}\\- c_{23} & -3 & - c_{34} & - c_{12} & 0 & c_{14} & - c_{24} & 0 & - c_{24}\\- c_{24} & - c_{34} & -3 & 0 & - c_{12} & - c_{13} & - c_{23} & - c_{23} & 0\\c_{13} & - c_{12} & 0 & -3 & - c_{34} & c_{24} & - c_{14} & c_{14} & 0\\c_{14} & 0 & - c_{12} & - c_{34} & -3 & - c_{23} & - c_{13} & 0 & c_{13}\\0 & c_{14} & - c_{13} & c_{24} & - c_{23} & -3 & 0 & - c_{12} & c_{12}\\0 & - c_{24} & - c_{23} & - c_{14} & - c_{13} & 0 & -2 & 0 & 0\\- c_{34} & 0 & - c_{23} & c_{14} & 0 & - c_{12} & 0 & -2 & 0\\- c_{34} & - c_{24} & 0 & 0 & c_{13} & c_{12} & 0 & 0 & -2\end{smallmatrix}\right).
\end{equation}
In the even block all the couplings are negative and follow from Eq.~\eqref{eq:S-hopping}: besides the
rules of $|T|=3$, $\ket{Q^+_{ij}}$ couples to $\ket{F^+_I}$ with $-c_{kl}$ ($\{k,l\}$ the complement of $\{i,j\}$)
if $i$ and $j$ belong to different halves of $\{I,I^c\}$. The odd block has the same pattern, with signs
fixed by the orientation of the states~\eqref{eq:S-QF}.

\begin{figure}[t]
\centering
\includegraphics[width=.6\linewidth]{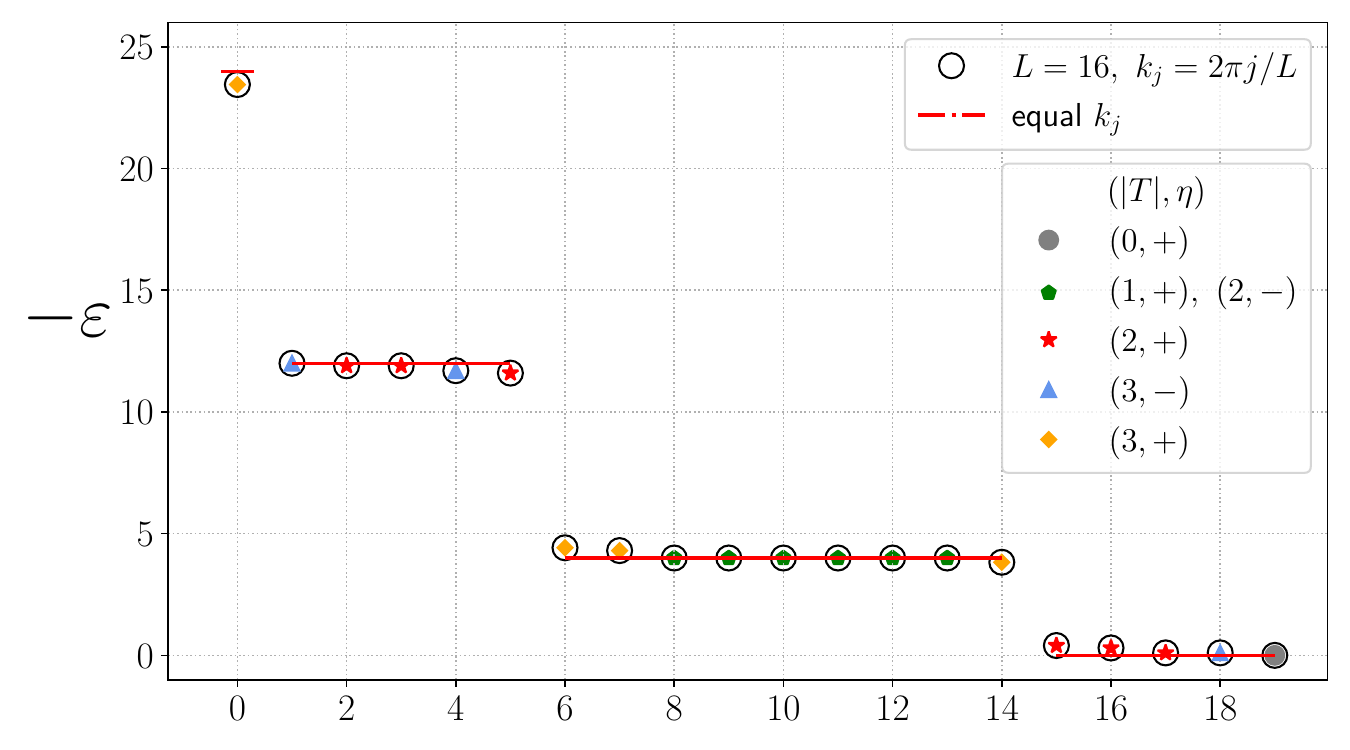}
\caption{Spectrum of $\mathcal{L}_3$ for $L=16$ and $k_j=2\pi j/L$. Circles: exact diagonalization. Horizontal lines: equal momenta. Pentagons: eigenvalue $-4$
($|T|=1$ and odd $|T|=2$ blocks). Triangles: odd $|T|=3$ block, including $\varepsilon=-12$. Diamonds:
even $|T|=3$ block, Eq.~\eqref{eq:S-T3-even}. Stars: even $|T|=2$ blocks. Full circle: steady state.}
\label{fig:S-n3}
\end{figure}

\paragraph{Summary.}
Table~\ref{tab:S-classes} lists the blocks for $n\le4$. The characteristic polynomials of $\mathcal{L}_3$
and $\mathcal{L}_4$ factorize accordingly; in particular, the three roots of the degree-$10$ polynomial of
the even $|T|=4$ block that vanish at equal momenta are the singlets of four spins $1$
(Sec.~\ref{sec:S-diffusive}). The spectrum of $\mathcal{L}_4$ is shown in Fig.~\ref{fig:schematic}(b),
that of $\mathcal{L}_3$ in Fig.~\ref{fig:S-n3}.
\begin{table}[t]
\centering
\renewcommand{\arraystretch}{1.25}
\begin{tabular}{c c c c}
\toprule
$|T|$ & parity & dim & eigenvalues\\
\midrule
$0$ & $+$ & $1$ & $0$\\
$1$ & $+$ & $1$ & $-4$\\
$2$ & $-$ & $1$ & $-4$\\
$2$ & $+$ & $2$ & $-6\pm2\sqrt{5+4\cos k_{ij}}$\\
$3$ & $-$ & $3$ & $-12$, $-6\pm2\sqrt{3+2\sum\cos k_{ij}}$\\
$3$ & $+$ & $4$ & roots of a quartic\\
$4$ & $-$ & $9$ & roots of a polynomial of degree $9$\\
$4$ & $+$ & $10$ & roots of a polynomial of degree $10$\\
\bottomrule
\end{tabular}
\caption{Blocks of $\mathcal{L}_n$ labelled by the set $T$ of correlators in the triplet and by the
spin-flip parity. For a given $n$ each block appears $\binom{n}{|T|}$ times: $6=1+2+(1+2)$ for $n=2$,
$20=1+3+3(1+2)+(3+4)$ for $n=3$, and $70=1+4+6(1+2)+4(3+4)+(9+10)$ for $n=4$. The $10$-fold eigenvalue $-4$
for $n=4$ comes from the four $|T|=1$ and the six odd $|T|=2$ blocks.}
\label{tab:S-classes}
\end{table}

\section{Diffusive limit and Gaudin structure for $\nu=2$}
\label{sec:S-diffusive}

\paragraph{Effective generator.}
We split Eq.~\eqref{eq:S-HT} as $H_T=H_0+V$, with $H_0=-2\vec S^2$ and
$V=\frac12\sum_{i<j\in T}k_{ij}^2(s^x_is^x_j+s^y_is^y_j)+O(k^4)$. In the symmetric frame $V$ has no term linear
in the momentum differences; in the original frame there is a term
$\propto\sin k_{ij}\,(s^x_is^y_j-s^y_is^x_j)$, which annihilates the singlets but contributes at order $k^2$
through second-order processes (End Matter). The eigenvalues of $H_0$ are $-2j(j+1)$, and the slow
modes are the total-spin singlets, with projector $P$, separated by a gap $4$ (in units of $\gamma$). To
leading order $H_{\rm eff}=\gamma PVP$. By the Wigner--Eckart theorem only the scalar part of $s^a_is^b_j$
has nonzero matrix elements between singlets, $Ps^a_is^b_jP=\frac{\delta_{ab}}{3}P\,\vec s_i\cdot\vec s_j\,P$, which gives
Eq.~\eqref{eq:Heff}. Its second form follows from $\sum_{j\in T}\vec s_j=0$ on the singlets, which also
makes $H_{\rm eff}$ invariant under a global shift of the momenta. For $|T|=2$, $\vec s_1\cdot\vec s_2=-2$ and
$H_{\rm eff}=-\frac23\gamma k_{12}^2$, the expansion of $\varepsilon_+=-6+2\sqrt{5+4\cos k_{12}}$. For $|T|=3$,
$\vec s_i\cdot\vec s_j=-1$ on the unique singlet and $H_{\rm eff}=-\frac{\gamma}{3}\sum_{i<j}k_{ij}^2$, the expansion of the
odd eigenvalue $-6+2\sqrt{3+2\sum_{i<j}\cos k_{ij}}$.

\paragraph{Validity.}
In the diffusive regime $\gamma t\,k_{ij}^2=O(1)$. The neglected terms give contributions
$\propto\gamma t\,k^4\sim1/(\gamma t)\to0$, while the $j\ge1$ sectors decay as $e^{-4\gamma t}$. Restricted to the
slow modes, $e^{\gamma t\mathcal{L}_n}\to e^{tH_{\rm eff}}$. The number of slow modes is
$\sum_m\binom{n}{m}R_m=C_n$, with $R_m=1,0,1,1,3,6,15,36,91,\dots$ the number of singlets of $m$ spins $1$
(Riordan numbers).

\paragraph{Gaudin structure.}
With the rational Gaudin Hamiltonians $R_i=\sum_{j\ne i}\vec s_i\cdot\vec s_j/(k_i-k_j)$, $[R_i,R_j]=0$, we write
$(k_i-k_j)^2=3(k_i^2+k_j^2)-2(k_i^2+k_ik_j+k_j^2)$, and use
$\sum_{i<j}(k_i^2+k_j^2)\,\vec s_i\cdot\vec s_j=-\sum_ik_i^2\vec s_i^{\,2}=-2\sum_ik_i^2$ on the singlets, and
$k_i^2+k_ik_j+k_j^2=(k_i^3-k_j^3)/(k_i-k_j)$. This gives Eq.~\eqref{eq:gaudin}. The Bethe equations
are Eq.~\eqref{eq:bae}, and the eigenvalues of $H_{\rm eff}$ are
\begin{equation}
	\label{eq:S-E-bethe}
	E=-\frac{2\gamma}{3}\Big(3\sum_{i\in T}k_i^2+\sum_{i\in T}k_i^3\,r_i\Big),\qquad
	r_i=\sum_{j\ne i}\frac{1}{k_i-k_j}+\sum_{a}\frac{1}{w_a-k_i}.
\end{equation}
Under $k_i\to k_i+c$ and $k_i\to\lambda k_i$ the roots transform as $w_a\to w_a+c$ and $w_a\to\lambda w_a$.

\paragraph{Example: $|T|=4$.}
The three singlets of four spins $1$ are labelled by the spin $j_{12}=j_{34}\in\{0,1,2\}$ of the pairs
$(12)$ and $(34)$. On the singlets $\vec s_1\cdot\vec s_3=\vec s_2\cdot\vec s_4$, $\vec s_1\cdot\vec s_4=\vec s_2\cdot\vec s_3$, and
$\vec s_1\cdot\vec s_4=-2-\vec s_1\cdot\vec s_2-\vec s_1\cdot\vec s_3$. With $a=k_{12}^2+k_{34}^2$, $b=k_{13}^2+k_{24}^2$ and
$c=k_{14}^2+k_{23}^2$,
\begin{equation}
	\label{eq:S-Heff-4}
	H_{\rm eff}=\frac{\gamma}{3}\Big[(a-c)A+(b-c)X-2c\,\openone\Big],\qquad
	A=\begin{pmatrix}-2&0&0\\0&-1&0\\0&0&1\end{pmatrix},\quad
	X=\begin{pmatrix}
		0&\frac{2}{\sqrt{3}}&0\\[2pt]
		\frac{2}{\sqrt{3}}&-\frac{1}{2}&-\sqrt{\frac{5}{12}}\\[2pt]
		0&-\sqrt{\frac{5}{12}}&-\frac{3}{2}
	\end{pmatrix},
\end{equation}
with $A=\vec s_1\cdot\vec s_2$ and $X=\vec s_1\cdot\vec s_3$. The matrix $X$ follows from symmetry: the
exchange $3\leftrightarrow4$ acts as $\Pi=\mathrm{diag}(1,-1,1)$ and maps $X$ to $\vec s_1\cdot\vec s_4$, so that
$X+\Pi X\Pi=-2-A$ fixes the diagonal and $X_{02}=0$, while the other entries follow from the spectrum of $X$,
equal to that of $A$. With $y=3E/\gamma$ and $e_1=a+b+c$, $e_2=ab+bc+ca$, $e_3=abc$,
\begin{equation}
	\label{eq:S-cubic}
	y^3+2e_1y^2+(7e_2-e_1^2)\,y-2e_1^3+8e_1e_2-10e_3=0 .
\end{equation}
The sum of the three slow rates is $-\frac{2\gamma}{3}\sum_{i<j}k_{ij}^2$. For $k_1=k_2$, $k_3=k_4$ ($a=0$, $b=c$)
the cubic factorizes as $y(y+b)(y+3b)$: the product of the two pair singlets is an exact zero mode,
which is the simplest instance of the pair manifolds of the cluster expansion.

\section{Solution of the Bethe equations}
\label{sec:S-bethe}

The Bethe states are built on the reference state with all the spins up, which has $S^z=|T|$. Each
root lowers $S^z$ by one, so that a singlet of $|T|$ spins $1$ requires $M=|T|$ roots $w_a$, solutions
of Eq.~\eqref{eq:bae}; the eigenvalues of $R_i$ and of $H_{\rm eff}$ then follow from
Eq.~\eqref{eq:S-E-bethe}. For spin-$1$ sites the roots typically form nearly colliding
complex-conjugate pairs, and a direct Newton iteration of Eq.~\eqref{eq:bae} from a generic starting
point is unstable. We use instead the following reformulation.

\paragraph{Heine--Stieltjes formulation.}
Let $Q(w)=\prod_{i\in T}(w-k_i)$ and $P(w)=\prod_{a=1}^{M}(w-w_a)$. Eqs.~\eqref{eq:bae} are equivalent to
the existence of a polynomial $V(w)$ such that
\begin{equation}
	\label{eq:S-heine}
	Q(w)\,P''(w)-2\,Q'(w)\,P'(w)+V(w)\,P(w)=0 .
\end{equation}
Indeed, at $w=w_a$ Eq.~\eqref{eq:S-heine} gives $P''(w_a)/P'(w_a)=2Q'(w_a)/Q(w_a)$, i.e.,
$2\sum_{b\neq a}(w_a-w_b)^{-1}=2\sum_i(w_a-k_i)^{-1}$. Comparing the degrees, $V$ is a polynomial of degree
$|T|-2$ with leading coefficient $M(2|T|-M+1)=|T|(|T|+1)$. Evaluating Eq.~\eqref{eq:S-heine} at $w=k_i$
and using $P'(k_i)/P(k_i)=\sum_{j\ne i}(k_i-k_j)^{-1}-r_i$, which is Eq.~\eqref{eq:S-E-bethe}, gives
\begin{equation}
	\label{eq:S-Vk}
	V(k_i)=2\,Q'(k_i)\Big[\sum_{j\ne i}\frac{1}{k_i-k_j}-r_i\Big],
\end{equation}
which fixes $V$ once the Gaudin eigenvalues $r_i$ are known. Equivalently, $\psi=P/Q$ satisfies the
Fuchsian equation
\begin{equation}
	\label{eq:S-schr}
	\psi''=\mathcal{E}(w)\,\psi,\qquad
	\mathcal{E}(w)=\sum_{i\in T}\frac{2}{(w-k_i)^2}+2\sum_{i\in T}\frac{r_i}{w-k_i},
\end{equation}
where $\mathcal{E}(w)$ is the eigenvalue of $\vec S(w)\cdot\vec S(w)$, with $\vec S(w)=\sum_i\vec s_i/(w-k_i)$. On the
singlets the large-$w$ behaviour of Eq.~\eqref{eq:S-schr} gives the sum rules $\sum_ir_i=0$ and
$\sum_ik_ir_i=-|T|$.

\begin{figure}[t]
\centering
\includegraphics[width=.9\linewidth]{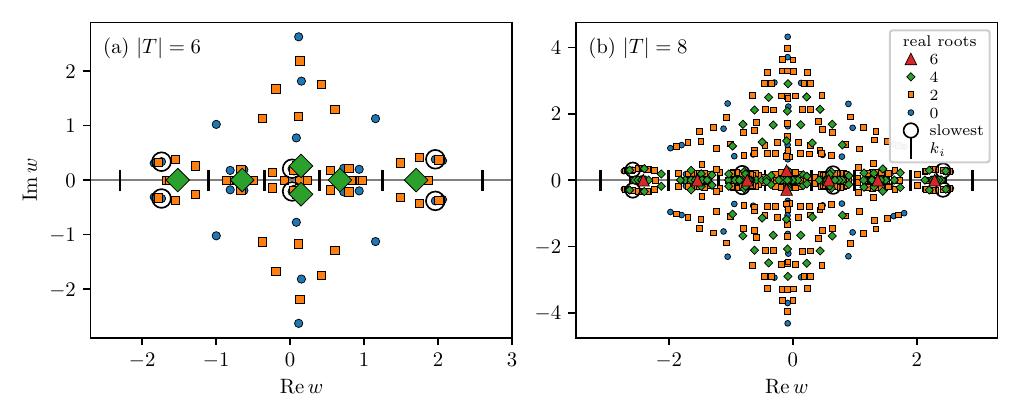}
\caption{Bethe roots $w_a$ of all the singlet states of the diffusive-limit generator, Eq.~\eqref{eq:bae},
in the complex plane. (a) $|T|=6$ ($15$ states), $k=(-2.3,-1.1,-0.35,0.4,1.25,2.6)$. (b) $|T|=8$ ($91$
states), $k=(-3.1,-2,-1.2,-0.45,0.3,1,1.9,2.9)$. The momenta (vertical bars) are in arbitrary units,
since the roots scale with them. Symbols and colours give the number of real roots of each state.
Open circles: the slowest state.}
\label{fig:S-roots}
\end{figure}

\paragraph{Spectral method.}
Rather than solving Eq.~\eqref{eq:S-heine} as a nonlinear problem for $P$ and $V$, we (i) construct
the $R_{|T|}$ singlets of $|T|$ spins $1$ as the zero modes of $\vec S^2$ in the $S^z=0$ sector; (ii)
diagonalize on them a generic linear combination $\sum_ic_iR_i$, which gives the vectors $(r_i)$ of all
the states at once and without spurious solutions; (iii) for each state, construct $V$ from
Eq.~\eqref{eq:S-Vk} and solve Eq.~\eqref{eq:S-heine}, which is \emph{linear} in the coefficients of
$P$. The roots of $P$, refined by a few Newton steps on Eq.~\eqref{eq:bae}, are the Bethe roots. For
$|T|\le8$ ($R_8=91$ singlets) this takes a few seconds. The roots satisfy Eq.~\eqref{eq:bae} to
$10^{-13}$, the $r_i$ obtained from them agree with those from step (ii) to $10^{-12}$, and the energies
of Eq.~\eqref{eq:S-E-bethe} agree with the direct diagonalization of
$H_{\rm eff}=-\frac\gamma3(\sum_ik_i\vec s_i)^2$ on the singlets to $10^{-12}$. For example, for
$k=(0.13,-0.41,0.27,0.55)$ we find $E/\gamma=-0.68265$, $-0.43866$ and $-0.17869$, the roots of the cubic
Eq.~\eqref{eq:S-cubic}. Fig.~\ref{fig:S-roots} shows the roots of all the singlet states for $|T|=6$ and $|T|=8$.

\section{Multipartite information}
\label{sec:S-multi}

\paragraph{Definition.}
Let $A_1,\dots,A_n$ be $n$ adjacent intervals. The $n$-partite information is~\cite{carollo2022entangled}
\begin{equation}
	\label{eq:S-In}
	I_n=\sum_{\emptyset\ne Y\subseteq\{A_1,\dots,A_n\}}(-1)^{|Y|+1}S_Y,
\end{equation}
where $S_Y$ is the entanglement entropy of the union of the intervals in $Y$, and $|Y|$ the number of
intervals in $Y$. For $n=2$ it is the mutual information, $I_2=S_{A_1}+S_{A_2}-S_{A_1A_2}$, and for
$n=3$ the tripartite information
\begin{equation}
	\label{eq:S-I3}
	I_3=S_{A_1}+S_{A_2}+S_{A_3}-S_{A_1A_2}-S_{A_1A_3}-S_{A_2A_3}+S_{A_1A_2A_3}.
\end{equation}
Equivalently, $I_n=I_{n-1}(A_1,\dots,A_{n-2},A_{n-1})+I_{n-1}(A_1,\dots,A_{n-2},A_n)-I_{n-1}(A_1,\dots,A_{n-2},A_{n-1}A_n)$,
with $I_1(A)=S_A$. The entropies of non-adjacent unions such as $A_1A_3$ are those of the union of disjoint
intervals.

\paragraph{Inclusion--exclusion.}
Suppose that the entropy of any union $X$ of intervals can be written as a sum of contributions of
some objects $c$ (here, the terms of the cluster expansion), $S_X=\sum_cf_c(X\cap\mathrm{supp}\,c)$, where each
contribution depends only on the part of $X$ that $c$ touches. Then, by inclusion--exclusion, the
contribution of $c$ to $I_n$ vanishes unless $c$ touches all the intervals $A_1,\dots,A_n$: if $c$ does not
touch $A_n$, the subsets $Y$ and $Y\cup\{A_n\}$ give the same $f_c$ with opposite signs. In particular, a
single pair of correlators touches at most two intervals and does not contribute to $I_n$ for
$n\ge3$; for ballistic quasiparticle pairs this gives $I_3=0$~\cite{carollo2022entangled}.

\section{General $\nu$}
\label{sec:S-nu}

\subsection{Bond pseudospins}
Any pair of unit-cell sites $(a,b)$ forms a two-level system, on which $(E_{ab}+E_{ba})/2$,
$i(E_{ab}-E_{ba})/2$ and $(E_{aa}-E_{bb})/2$ act as the components of a spin $1/2$. As for the spins
$\vec s_j$ of Sec.~\ref{sec:S-spin}, their commutators with correlator $j$ define a pseudospin
$\vec J^{(ab)}_j$ of the pair $(a,b)$,
\begin{equation}
	J^{(ab)}_{x,j}=\mathrm{ad}\Big[\frac{E_{ab}+E_{ba}}{2}\Big],\qquad
	J^{(ab)}_{y,j}=\mathrm{ad}\Big[\frac{i(E_{ab}-E_{ba})}{2}\Big],\qquad
	J^{(ab)}_{z,j}=\mathrm{ad}\Big[\frac{E_{aa}-E_{bb}}{2}\Big],
\end{equation}
with $\mathrm{ad}(X)=[X,\cdot\,]$, and we write $\vec J^{(ab)}=\sum_j\vec J^{(ab)}_j$ for the total pseudospin of the
$n$ correlators. (In group-theory language, each pair $(a,b)$ corresponds to a root of $su(\nu)$,
and $\vec J^{(ab)}$ generates the associated $su(2)$ subalgebra.) The noise on the bond $(\rho,\rho+1)$
only moves particles between the sites $\rho$ and $\rho+1$, so that it involves only the pseudospin of
this pair: $\mathcal{H}^{(j)}_{\rho x}=\sqrt2J^{(\rho,\rho+1)}_{x,j}$ and $\mathcal{H}^{(j)}_{\rho y}=-\sqrt2J^{(\rho,\rho+1)}_{y,j}$ for
the bonds inside the cell, and Eq.~\eqref{eq:Ln} becomes
\begin{equation}
	\label{eq:S-L-roots}
	\mathcal{L}_n=-\sum_{\rho=0}^{\nu-2}\Big[\big(J^{(\rho,\rho+1)}_x\big)^2+\big(J^{(\rho,\rho+1)}_y\big)^2\Big]
	-\Big[\big(\tilde{J}^{(\nu-1,0)}_x\big)^2+\big(\tilde{J}^{(\nu-1,0)}_y\big)^2\Big].
\end{equation}
Each bond thus contributes the transverse part of the square of its total pseudospin. Only the bond
that crosses the cell carries the momenta: its pseudospin is rotated about the $z$ axis,
$\tilde{\vec J}^{(\nu-1,0)}=e^{-iK}\vec J^{(\nu-1,0)}e^{iK}$, with $K=\sum_jk_j\,\mathrm{ad}(E_{00})_j$. For $\nu=2$ the two
bonds connect the same pair of sites, and Eq.~\eqref{eq:S-L-roots} reduces to
Eq.~\eqref{eq:two-casimirs}; for $\nu=3$ the three bonds connect the three different pairs. The
numbers $Q_\rho$ of row minus column indices equal to $\rho$ (Sec.~\ref{sec:S-moments}) are conserved,
and the block structure~\eqref{eq:S-blocks} holds with $T$ the set of correlators that are not
proportional to the identity.

\subsection{Equal momenta and zero modes}
At equal momenta the twist disappears, because each bond term contains a hopping and its reverse,
with phases $\omega_\rho(k_j)\bar\omega_\rho(k_l)=1$. The total $su(\nu)$ ``spin'' of the $n$ correlators is
measured by the quadratic Casimir, the analogue of $\vec S^2$, which is the sum of the transverse
parts of all the $\nu(\nu-1)/2$ pseudospins plus diagonal terms,
$C_2=\sum_{a<b}[(J^{(ab)}_x)^2+(J^{(ab)}_y)^2]+\sum_cH_c^2$, normalized as $C_2=\nu$ for a single traceless
correlator. In the sector $Q_\rho=0$ the diagonal terms vanish and $J^{(ab)}_z=0$, so that
\begin{equation}
	\label{eq:S-L-eq-nu}
	\mathcal{L}_n\big|_{\rm eq.\ mom.}=-C_2^{su(\nu)}+\sum_{(a,b)\notin{\rm bonds}}\big(\vec J^{(ab)}\big)^2,
\end{equation}
where the sum runs over the pairs of unit-cell sites that are not connected by a bond.

\emph{$\nu=3$.} The three bonds $01,12,20$ connect all the pairs of sites, and
$\mathcal{L}_n|_{\rm eq.\ mom.}=-C_2^{su(3)}$, with eigenvalues $-C_2=0,-3,-6,-8,-12,-15,\dots$ for the
$su(3)$ multiplets $\mathbf1,\mathbf8,\mathbf{10}\oplus\overline{\mathbf{10}},\mathbf{27},\mathbf{35}\oplus\overline{\mathbf{35}},\mathbf{64},\dots$ (checked numerically for $n\le3$).

\emph{$\nu=4$.} The bonds $01,12,23,30$ connect four of the six pairs; the two missing pairs, $02$ and
$13$, have no site in common, so that their pseudospins commute. Hence
$\mathcal{L}_n|_{\rm eq.\ mom.}=-C_2^{su(4)}+(\vec J^{(02)})^2+(\vec J^{(13)})^2$, and the levels are
$\varepsilon=-C_2+j_{02}(j_{02}+1)+j_{13}(j_{13}+1)$, labelled by the $su(4)$ multiplet and by the two
pseudospins $j_{02},j_{13}$, which are integers for $Q_\rho=0$. For $n=1$ ($C_2=4$) this gives
$\varepsilon=-4,-2,-2$; for $n=2$ the spectrum is
$0^{\times2},-2^{\times9},-4^{\times8},-6^{\times6},-8^{\times2},-10$. For $\nu\ge5$ the missing pairs share a site, their
pseudospins do not commute, and no such simple formula exists.

\emph{Zero modes.} For any $\nu$, $\mathcal{L}_n$ is minus a sum of squares of Hermitian operators, so that
its zero modes are the states annihilated by all the bond pseudospins. Since the bonds connect all
the sites, the commutators of the bond pseudospins generate all the $su(\nu)$ rotations, and the zero
modes are the $su(\nu)$ singlets, i.e., the states invariant under a common unitary rotation
$G_j\to UG_jU^\dagger$ of all the correlators. This holds also for $\nu\ge4$, where
$\mathcal{L}_n|_{\rm eq.\ mom.}$ is not simply a Casimir. Their numbers are $2,6,23$ for $\nu=3$ and $2,6,24$
for $\nu=4$, for $n=2,3,4$.

\subsection{The case $\nu=3$}

\paragraph{Gell-Mann matrices.}
We use the Gell-Mann matrices, normalized as $\Tr(\lambda^a\lambda^b)=2\delta_{ab}$. In terms of the matrix units,
\begin{equation}
\begin{aligned}
&\lambda^1=E_{01}+E_{10}, \qquad &&\lambda^2=-i(E_{01}-E_{10}),\qquad &&\lambda^3=E_{00}-E_{11},\\
&\lambda^4=E_{02}+E_{20}, &&\lambda^5=-i(E_{02}-E_{20}), &&\lambda^6=E_{12}+E_{21},\\
&\lambda^7=-i(E_{12}-E_{21}), &&\lambda^8=\tfrac{1}{\sqrt3}(E_{00}+E_{11}-2E_{22}).
\end{aligned}
\end{equation}
The pairs $(\lambda^1,\lambda^2)$, $(\lambda^4,\lambda^5)$ and $(\lambda^6,\lambda^7)$ are Pauli matrices embedded in the pairs of unit-cell
sites $(0,1)$, $(0,2)$ and $(1,2)$, while the diagonal $\lambda^3,\lambda^8$ play the role of $\sigma^z$. The six
noise generators are
\begin{equation}
\label{eq:S-H-nu3}
H_{0x}=\frac{\lambda^1}{\sqrt2},\quad H_{0y}=\frac{\lambda^2}{\sqrt2},\quad
H_{1x}=\frac{\lambda^6}{\sqrt2},\quad H_{1y}=\frac{\lambda^7}{\sqrt2},\quad
H_{2x}(k)=\frac{\cos k\,\lambda^4+\sin k\,\lambda^5}{\sqrt2},\quad
H_{2y}(k)=\frac{\sin k\,\lambda^4-\cos k\,\lambda^5}{\sqrt2}.
\end{equation}
Only the bond that crosses the cell depends on
the momentum, through a rotation by the angle $k$ in the plane $(\lambda^4,\lambda^5)$; the diagonal generators do
not appear, since the noise only contains hoppings.

\paragraph{A correlator as a quark--antiquark pair.}
Under $G\to UGU^\dagger$ the row index transforms in the fundamental $\mathbf3$ and the column index in
$\bar{\mathbf3}$, so that $\mathbf3\otimes\bar{\mathbf3}=\mathbf1\oplus\mathbf8$. The singlet is the identity, i.e., the total
density in the cell. The octet contains the six coherences $E_{\rho\sigma}$, $\rho\ne\sigma$, and two traceless
diagonal combinations. Since $\bar{\mathbf3}\ne\mathbf3$, a correlator cannot be viewed as two copies of the same
representation, and the ``two spins $1/2$'' construction of Sec.~\ref{sec:S-spin} has no analogue for
$\nu=3$. With $T^a_j=\mathrm{ad}(\lambda^a/2)$ on correlator $j$, each matrix unit has definite ``magnetic quantum
numbers'', the eigenvalues of the two diagonal generators $T^3_j,T^8_j$: $(\pm1,0)$ for $E_{01},E_{10}$,
$\pm(\frac12,\frac{\sqrt3}{2})$ for $E_{02},E_{20}$, $\pm(-\frac12,\frac{\sqrt3}{2})$ for $E_{12},E_{21}$, and $(0,0)$ for the occupations
$E_{00},E_{11},E_{22}$, which are the analogue of $E_{00},E_{11}$ for $\nu=2$.

\paragraph{Casimir form.}
With $\mathcal{A}_{ab}=\sum_j\mathrm{ad}(E_{ab})_j$, $\mathcal{A}_{ab}^\dagger=\mathcal{A}_{ba}$, each bond contributes
$-\frac12(\mathcal{A}_{ab}\mathcal{A}_{ba}+\mathcal{A}_{ba}\mathcal{A}_{ab})$ at equal momenta [cf. Eq.~\eqref{eq:S-L-bond}], and for $\nu=3$ the
three bonds cover all the pairs of unit-cell sites:
$\mathcal{L}_n|_{\rm eq.\ mom.}=-\frac12\sum_{a\ne b}\mathcal{A}_{ab}\mathcal{A}_{ba}$. The completeness relation
$\sum_a\lambda^a\otimes\lambda^a=2\sum_{ab}E_{ab}\otimes E_{ba}-\frac23\openone\otimes\openone$ and $\mathrm{ad}(\openone)=0$ give
$C_2=\sum_a(\sum_jT^a_j)^2=\frac12\sum_{a\ne b}\mathcal{A}_{ab}\mathcal{A}_{ba}+\frac12\sum_aQ_a^2$. Hence
\begin{equation}
	\mathcal{L}_n\big|_{\rm eq.\ mom.}=-C_2+\frac12\sum_{a=0}^2Q_a^2\;\xrightarrow{\;Q_a=0\;}\;-C_2^{su(3)},
	\qquad C_2(p,q)=\frac{p^2+q^2+pq+3p+3q}{3},
\end{equation}
for the $su(3)$ multiplet labelled by $(p,q)$, as in the quark model ($\mathbf8=(1,1)$, $\mathbf{10}=(3,0)$). On a block $T$, $C_2=3|T|+2\sum_{i<j}T_i\cdot T_j$, so that
$H_T=-3|T|-2\sum_{i<j\in T}T_i\cdot T_j$, to be compared with $H_T=-4|T|-4\sum_{i<j}\vec s_i\cdot\vec s_j$ for $\nu=2$. For a
single correlator, $\mathcal{L}_1E_{00}=-2E_{00}+E_{11}+E_{22}$, a discrete Laplacian on the triangle of unit-cell sites,
with eigenvalues $0$ (total density) and $-3=-C_2(\mathbf8)$ (density imbalances between unit-cell sites); for $\nu=2$ the rate is $4$.

\end{document}